\documentclass{article}

\def\anon{0}

\usepackage{graphicx} % Required for inserting images
\usepackage[numbers]{natbib}
\usepackage{csquotes}
\usepackage[margin=1in]{geometry}
\usepackage[table,xcdraw]{xcolor}
\usepackage[normalem]{ulem} % Strikeout

\usepackage[ruled,vlined,linesnumbered]{algorithm2e}
\usepackage{amsmath, amsthm, amsfonts, amssymb, thm-restate, thmtools, mathtools}
\usepackage{bm}

\usepackage[backref=page]{hyperref}
\usepackage[noabbrev,nameinlink]{cleveref}

\definecolor{mygreen}{RGB}{10,70,250}
\definecolor{myred}{RGB}{80,150,20}
\hypersetup{
     colorlinks=true,
     citecolor= mygreen,
     linkcolor= myred,
     urlcolor=black
}

\allowdisplaybreaks

\newcommand{\E}{\mathbb{E}}
\renewcommand{\epsilon}{\varepsilon}
\renewcommand{\emptyset}{\varnothing}
\newcommand{\mc}[1]{\mathcal{#1}}
\newcommand{\ol}[1]{\overline{#1}}
\newcommand{\card}[1]{|#1|}

\newcommand{\Ot}{\widetilde{O}}
\newcommand{\Omegat}{\widetilde{\Omega}}
\newcommand{\poly}{\textnormal{poly}}
\newcommand{\ceil}[1]{\left\lceil #1 \right\rceil}

\newcommand{\EDCS}{\mathsf{EDCS}}
\newcommand{\MM}{\mathsf{MM}}

\crefname{lemma}{Lemma}{Lemmas}
\crefname{theorem}{Theorem}{Theorems}
\crefname{result}{Result}{Results}
\crefname{property}{Property}{Properties}
\crefname{claim}{Claim}{Claims}
\crefname{corollary}{Corollary}{Corollaries}
\crefname{definition}{Definition}{Definitions}
\crefname{observation}{Observation}{Observations}
\crefname{proposition}{Proposition}{Propositions}
\crefname{assumption}{Assumption}{Assumptions}
\crefname{line}{Line}{Lines}
\crefname{figure}{Figure}{Figures}
\creflabelformat{property}{(#1)#2#3}
\crefname{equation}{}{}
\crefname{section}{Section}{Sections}
\crefname{appendix}{Appendix}{Appendices}
\crefname{algorithm}{Algorithm}{Algorithms}

\newtheorem{theorem}{Theorem}

\newtheorem{lemma}{Lemma}[section]

\newtheorem{corollary}[lemma]{Corollary}

\newtheorem{definition}[lemma]{Definition}
\newtheorem{claim}[lemma]{Claim}

\newtheorem{observation}[lemma]{Observation}

\newtheorem*{open*}{Open Problem}

\newtheorem*{problem*}{Problem}

\usepackage[most]{tcolorbox}

\newtcolorbox{graybox}{
    colback=gray!15,    % Background color (light gray)
    colframe=black,     % Border color
    boxrule=0.5pt,      % Border thickness
    arc=1pt,            % Rounded corners
    left=6pt,           % Left padding
    right=6pt,          % Right padding
    top=4pt,            % Top padding
    bottom=4pt,         % Bottom padding
}

\usepackage[dvipsnames]{xcolor}

\ifnum\anon=0
\newcommand{\aanote}[1]{{\color{blue} [Amir: #1]}}
\newcommand{\ali}[1]{\textcolor{red}{\sf{[Ali: #1]}}}
\newcommand{\avrim}[1]{\textcolor{purple}{\sf{[Avrim: #1]}}}
\else  
\newcommand{\aanote}[1]{}
\newcommand{\ali}[1]{}
\newcommand{\avrim}[1]{}

\fi 

\SetKwComment{tcp}{\textcolor{blue}{$\triangleright$}\ }{}

\SetCommentSty{bluecomment}

\title{Stochastic Matchings and Maximality}

\if\anon1{}\else{
\author{
Amir Azarmehr\thanks{Northeastern University, Boston, Massachusetts, USA; 
while an intern at the Toyota Technological Institute at Chicago (TTIC). 
Supported in part by NSF CAREER grant CCF-2442812 and a Google Research Award
Email: \texttt{azarmehr.a@northeastern.edu}.} \and 
Avrim Blum\thanks{Toyota Technological Institute at Chicago, Chicago, Illinois, USA. Supported in part by NSF grant ECCS-2216899. Email: \texttt{avrim@ttic.edu}.} \and
Ali Vakilian\thanks{Rutgers Business School, New Brunswick, New Jersey, USA. 
Supported in part by NSF CAREER award CAIF-2638918.
Email: \texttt{a.vakilian@rutgers.edu}.}
}
}\fi 

\date{}

\begin{document}

\maketitle
{
    \apptocmd{\abstract}{\setlength{\parskip}{5pt}}{}{}
    \begin{abstract}
We study \emph{maximal} matchings in the well-established \emph{stochastic setting} of Blum et al.\ [EC 2015].
Given a graph $G$, each edge is independently realized with probability $p$ to form the realized subgraph $G_p \subseteq G$, which is unknown to the algorithm.
The algorithm must query a subset of edges $Q$ to find out which ones are realized, $Q_p = Q \cap G_p$, and then produce a matching $M \subseteq Q_p$ that is maximal with respect to the entire realized subgraph $G_p$.

In the non-adaptive case, where the queries are fixed up front, this problem is harder than approximating the maximum matching in the realized subgraph.
Computing a maximal matching with high probability requires $\Omega(\frac{n \log n}{p})$ queries, while the $(1 - \epsilon)$-approximation of the maximum matching can be achieved using $O(n \cdot \textnormal{poly}(\frac{1}{p}) )$ queries.

Our main contributions concern the non-adaptive setting. We first present a polynomial-time algorithm that, given a bipartite graph, computes a maximal matching with high probability using $\widetilde{O}(n^{1.5}/\sqrt{p})$ queries. This is the first nontrivial algorithm for stochastic maximal matching with subquadratic query complexity, partially resolving an open problem posed by Behnezhad, Blum, and Derakhshan [SODA 2022]. Additionally we show that, if computational efficiency is not required, a maximal matching can be computed using $O(n\log^2(n)/p)$ queries, matching the existing lower bound up to a logarithmic factor. Finally, for regular bipartite graphs, we give a polynomial-time algorithm with query complexity $O(n\log(n)/p)$.

We also study the problem under limited adaptivity. We present simple algorithms that achieve near-optimal query complexity with a small number of adaptive query rounds. In particular, we obtain a tradeoff between adaptivity and query complexity, using $\lceil 1/\varepsilon\rceil$ rounds and $\widetilde{O}(n^{1+\varepsilon}/p)$ queries per round. We also give an algorithm that uses $O(\log n/p)$ rounds and $O(n/p)$ expected total queries.
\end{abstract}
}
\clearpage

\newcommand{\naqc}{n^{1.5}/\sqrt{p}}
\section{Introduction}

Motivated by applications in \emph{kidney exchange},
\citet{BlumDHPSS15} introduced the \emph{stochastic matching problem}:
Given an underlying graph $G = (V, E)$, a subgraph $G_p \subseteq G$ is \emph{realized} unknown to the algorithm, where each edge $e \in E$ appears in $G_p$ independently with probability $p_e$.
The goal of the algorithm is to query a \emph{sparse} subset of edges $Q \subseteq E$ to find the ones that are realized, and then use them to produce a matching.
Two types of algorithms are studied: {\em non-adaptive}, which commit to the entire set of queries up front and issue them in a single batch; and {\em adaptive}, which proceed in (ideally) a small number of rounds, issuing queries in batches and choosing each batch after observing the outcomes of the earlier ones.
Let $Q_p = Q \cap G_p$ denote the realized queried edges and let $\mu(H)$ denote the size of the maximum matching in a graph $H$. An algorithm for approximating the maximum matching has an approximation ratio $\alpha$ if $\E[\mu(Q_p)] \geq \alpha \cdot \E[\mu(G_p)]$.

Approximating the maximum matching has since been extensively studied \cite{AssadiKL17,MaeharaY20,BehnezhadR18,BehnezhadFHR19,AssadiB19,BehnezhadD0HR19,BehnezhadDH20,BehnezhadD20} both with adaptive and non-adaptive queries,
with the state-of-the-art algorithms achieving, for any $\epsilon >0$, 
a $(1 - \epsilon)$-approximation using $O(\frac{\log(1/\epsilon p)}{\epsilon p})$ rounds of adaptivity and $O(n)$ queries per round \cite{AssadiKL19};
while non-adaptive algorithms obtain
a $0.68$-approximation using $O(n / p)$ queries~\cite{DerakhshanS25},
and a $(1 - \epsilon)$-approximation using $O(n / p^{\exp(1/\epsilon^2)})$ queries~\cite{AzarmehrBGR25}.
Beyond maximum matching, several related graph problems have been studied in the stochastic model where components fail probabilistically. 
In particular, several works have studied approximating the minimum vertex cover~\cite{DerakhshanDH23,DerakhshanSX25,BehnezhadBD22}, with the most recent result achieving a $(1 + \epsilon)$-approximation using $O_\epsilon(n / p)$ queries~\cite{BrandGPPSSSV26}.
Other problems studied in this model include minimum spanning tree~\cite{GoemansV06} and packing problems~\cite{DughmiKP23}.

We study \emph{maximal matching} in this setting:
The algorithm must produce a matching in $Q_p$ that is maximal with respect to the entire realized subgraph $G_p$, meaning every edge of $G_p$ must be adjacent to an edge of the output matching.

\begin{graybox}
    \begin{problem*}
        In the \textbf{stochastic maximal matching} problem, each edge of a graph $G$ is independently realized with probability $p$, where $p \ge \Omega(\log n / n)$, producing a realized subgraph $G_p = (V, E_p) \subseteq G$ unknown to the algorithm.
        The algorithm queries a ``small'' subset of edges $Q$, and learns which are realized, $Q_p = Q \cap E_p$.
        The goal is for the algorithm to output a matching $M \subseteq Q_p$ that is maximal in $G_p$, with high probability (i.e., $1 - \poly(\frac{1}{n})$). 
    \end{problem*}
\end{graybox}

Beyond providing a $1/2$-approximation to the maximum matching, maximality gives a post-realization local guarantee: no realized edge has both endpoints unmatched. 
Thus, requiring maximality is natural in the kidney-exchange applications that motivated the stochastic matching model~\cite{BlumDHPSS15,BlumGPS13}. 
In this setting, each vertex corresponds to a patient-donor pair, an edge of the graph represents two pairs potentially compatible for an exchange, and a realized edge represents true compatibility determined by an expensive crossmatch test (i.e., the query).
Thus, a realized edge between two unmatched patient-donor pairs corresponds to a feasible exchange that was not carried out. 
While an approximation guarantee bounds the number of missed exchanges, it does not rule out such a failure for any particular pair. Maximality, by contrast, rules out all such failures, providing an individual, ex-post guarantee.
We further remark that a maximal matching can be combined with an $\alpha$-approximate maximum matching to obtain one that is both maximal and $\alpha$-approximate.\footnote{Given a maximal matching $M_1$ and an $\alpha$-approximate maximum matching $M_2$, we can obtain a matching $M_3$ by starting from $M_1$ and augmenting with respect to $M_1 \cup M_2$ until there are none left.
As a result, the set of vertices covered by $M_3$ contains that of $M_1$, hence $M_3$ is a maximal matching, and its size is at least as large as $M_2$, hence $M_3$ is $\alpha$-approximate. Therefore, an algorithm for stochastic maximal matching that uses $q_1$ queries can be added onto an $\alpha$-approximate algorithm that uses $q_2$ queries, to obtain an algorithm that satisfies both requirements using $q_1 + q_2$ queries.}

The distinction between maximality and approximating the maximum matching has also played an important role in other computational models.
In the Massively Parallel Computation (MPC) model, $(1 + \epsilon)$-approximations were known in $O(\log \log n)$ rounds using $O(n)$ space per machine~\cite{AssadiBBMS19,GhaffariGKMR18,CzumajLMMOS20}, whereas maximal matching remained less understood: the algorithms required either polylogarithmically many rounds or $O(n^{1 + \epsilon})$ space per machine~\cite{GhaffariU19,LattanziMSV11}.
Subsequently, \citet*{BehnezhadHH19} closed this gap, giving an $O(\log \log \Delta)$-round algorithm that used $O(n)$ space per machine, highlighting that the techniques for approximating the maximum matching did not directly extend to maximality.

The gap between the techniques used for approximation and maximality is in part due to the slack allowed by approximation guarantees.
Algorithms for maximum matching can discard vertices as long as the resulting loss in matching value is bounded by an $\epsilon$-fraction of the optimum.
For example,
\cite{AssadiKL19} remove vertices as part of their sparsification subroutine;
\cite{CzumajLMMOS20} repeatedly compute constant approximations and eventually discard the residual subgraph once its maximum matching is sufficiently small; and
\cite{AssadiBBMS19} search for augmenting paths while removing groups of vertices that consist mostly of \enquote{dead ends}.
In contrast, maximality allows no such slack: even a single remaining edge whose endpoints are unmatched violates maximality.
Hence, such techniques are simply not applicable to maximal matchings.

We now examine the problem more closely. When full adaptivity is allowed, i.e., the algorithm can query edges one by one,
the following simple algorithm computes a maximal matching using $O(n/p)$ queries:
The algorithm iterates over the vertices in arbitrary order. For each vertex, it queries previously-not-queried edges for which the other endpoint is still unmatched. This continues until either the vertex has no remaining edges, or the queried edge is realized, at which point it is added to the matching. 
This algorithm uses at most $n/p$ queries in expectation, and $(1 + o(1))n/p$ queries with high probability, since the number of queries made per vertex is a geometric variable of mean $1/p$ (truncated at the degree of the vertex).
We argue later in the section that $\Omega(n/p)$ queries are necessary to compute a maximal matching.
Therefore, the fully adaptive setting is trivially resolved with matching upper and lower bounds, and we restrict our attention to {\em non-adaptive} algorithms and algorithms {\em with limited adaptivity}.

In the non-adaptive case, maximal matching is strictly harder than approximating the maximum matching as it requires $\Omega(\frac{n \log n}{p})$ queries. For example, consider the complete bipartite graph. Assuming $\Omega(\frac{\log n}{n^{1 - c}}) \leq p \leq 1 - c$ for a constant $c$, if the algorithm only makes $\frac{c}{10} n \log(n) / p$ queries, then for at least half of the vertices on each side, at most $c \log(n) / p$ adjacent edges are queried. For such vertices, the probability that none of the queried edges are realized is:
$$
(1 - p)^{c \log(n) / p} = \Theta(n^{-c}).
$$
Therefore, $\Omega(n^{1-c})$ vertices on each side have no realized queried edges.
Of the $\Omega(n^{2-2c})$ edges between these vertices, at most $O(n^{1-c}) \cdot c \log(n) / p$ of them are queried.
Hence, the number of unqueried edges is at least $n^{2-2c}$, and with high probability one of them is realized.
That is, there exists a realized edge whose endpoints are singletons in $Q_p$, implying that the algorithm cannot produce a maximal matching.
(see \cite[Theorem 7.2]{BehnezhadBD22} for a detailed proof).

Finally, we remark that any algorithm that returns a maximal matching with high probability has the following property:
Given an edge $(u, v)$, with high probability, either $(u, v)$ is queried by the algorithm, or at least one of $u$ and $v$ is matched by the algorithm.
Otherwise, there would be a non-negligible probability that $(u, v)$ is realized while it is not queried and neither of $u$ or $v$ are matched, in which case the algorithm would not be able to return a maximal matching.
Due to this property, any algorithm that returns a maximal matching with high probability is robust against adversarial addition of edges (from $G$) to $G_p$.
That is, the algorithm still works if, before the queries, an adversary views the randomly realized subgraph $G_p$ and realizes any additional edges of $G$.
This includes, as a special case, the setting where each edge $e$ is allowed to have a different realization probability $p_e$, and $p \coloneqq \min_e p_e$.

\subsection{Our Contributions}

Our main contributions concern the non-adaptive setting. We present the first polynomial-time algorithm with subquadratic query complexity for stochastic maximal matching on bipartite graphs, using $\widetilde{O}(n^{1.5}/\sqrt{p})$ queries. We then show that, if computational efficiency is not required, the number of queries can be reduced to $O(n \log^2(n) /p)$, matching the lower bound up to a logarithmic factor. Finally, for regular bipartite graphs, we obtain the optimal $O(n\log(n)/p)$ query complexity with a polynomial-time algorithm.

\begin{graybox}
    \begin{restatable}{theorem}{TheoremNA}\label{thm:na}
        In the stochastic setting with realization probability $p$, there exists a non-adaptive polynomial-time algorithm that, given a bipartite graph $G$, with high probability,
        computes a maximal matching in the realized edges using $\Ot(\naqc)$ queries.
    \end{restatable}
\end{graybox}
This partially resolves an open problem of~\citet*[SODA'22]{BehnezhadBD22}, which asked whether one can obtain a non-trivial (i.e., $o(n^2)$) query bound for maximal matching in the stochastic model. Our result settles the question for the bipartite case.

A key component in this algorithm is the \emph{edge-degree-constrained subgraph} (EDCS).
Introduced by \citet{BernsteinS15}, this versatile graph sparsifer has been instrumental in obtaining approximations of the maximum matching in a variety of settings \cite{BernsteinS16,AssadiB19,AssadiBBMS19,GrandoniSSU22,AzarmehrB23,Behnezhad23,BhattacharyaKS23,Bernstein24,HashemiW24}.
By contrast, its applicability to \emph{maximal} matching is far less understood: To the best of our knowledge, the only prior use is the recent work of \citet*{BernsteinBKS25}, which leverages the EDCS degree balance to maintain a dynamic maximal matching. Our results show that this perspective extends beyond the dynamic setting and highlight the broader potential of EDCS for computing maximal matchings.

We next show that a substantially better query complexity can be achieved if computational efficiency is not required:

\begin{graybox}
    \begin{restatable}{theorem}{TheoremNAnlogn}\label{thm:na-nlogn}
        There exists a non-adaptive algorithm that, given a bipartite graph $G$, with high probability, computes a maximal matching in the realized edges using $O(n \log^2(n) / p)$ queries.
    \end{restatable}
\end{graybox}

This matches the $\Omega(n\log(n)/p)$ lower bound up to a logarithmic factor. However, unlike the algorithm of \cref{thm:na}, this algorithm cannot be implemented in polynomial time. It requires repeatedly extracting $d$-regular subgraphs for $d = \Theta(\frac{\log n}{p})$. which is NP-hard even when $d=3$~\cite{Plesnik84}. We remark that computationally inefficient, query-efficient algorithms have also been studied for other fundamental problems. For example, the state-of-the-art result for stochastic vertex cover of~\citet[STOC'26]{BrandGPPSSSV26} gives a deterministic non-adaptive $(1+\varepsilon)$-approximation using $O(n/(\varepsilon^5p))$ queries, essentially matching the $\Omega(n/p)$ lower bound, while not being computationally efficient in general.

 Finally, we show that the optimal query complexity can be achieved efficiently (i.e., in polynomial time) when the input graph is regular:
 
 \begin{graybox}
    \begin{restatable}{theorem}{TheoremNARegularnlogn}\label{thm:na-regular-nlogn}
        There exists a non-adaptive algorithm that, given a regular bipartite graph $G$, with high probability,
        computes a maximal matching in the realized edges using $O(n \log(n) / p)$ queries.
    \end{restatable}
\end{graybox}

We note that this result uses substantially different techniques from \cref{thm:na-nlogn}. Although a $d$-regular subgraph can be computed efficiently when the input graph is itself regular, the algorithm of \cref{thm:na-nlogn} modifies the graph after extracting the subgraph. Consequently, the graph will not remain regular after the first iteration, so the same approach does not yield a polynomial-time algorithm on regular inputs.

We now turn our attention to algorithms with limited adaptivity: The queries are made in batches (rounds), where the queries made in the next round may depend on the answers to the previous queries.
The number of rounds serves as a measure of adaptivity for algorithms.
We show that a linear number of queries suffice when $O(\log(n) /p)$ rounds of adaptivity are allowed:

\begin{graybox}
    \begin{restatable}{theorem}{TheoremALog}\label{thm:alog}
        There exists a polynomial-time algorithm that, with high probability, computes a maximal matching in general graphs, using $O(\log(n) / p)$ rounds of adaptivity and $O(n / p)$ total queries in expectation.
    \end{restatable}
\end{graybox}
We remark that the query complexity of our algorithm matches the best possible even for a fully adaptive algorithm that may query edges one by one. Indeed, consider the complete graph in which each edge is realized independently with probability $p$. Any fully adaptive algorithm must make $\Omega(n/p)$ queries merely to reveal $\Omega(n)$ realized edges, since each query succeeds independently with probability $p$. Moreover, when $p=\Omega(\log (n)/n)$, the realized subgraph has a perfect matching, with high probability; hence any maximal matching contains at least $n/4$ edges. It follows that $\Omega(n/p)$ queries is unavoidable. Consequently,~\cref{thm:alog} shows $O(\log (n)/p)$ rounds of adaptivity suffice to match the power of fully adaptive algorithms.

Moreover, we establish a trade-off between the rounds of adaptivity and the query complexity:

\begin{graybox}
    \begin{restatable}{theorem}{TheoremTradeOff}\label{thm:to}
        There exists a polynomial time algorithm that, given a parameter $0 < \epsilon < 1$, with high probability, computes a maximal matching in general graphs, using $\ceil{1/\epsilon}$ rounds of adaptivity and $\Ot(n^{1 + \epsilon} / p)$ queries per round.    
    \end{restatable}
\end{graybox}

Note that the trade-off captures \cref{thm:alog} up to logarithmic factors, but it does not capture \cref{thm:na} as it requires at least two rounds of adaptivity, with a query complexity of $\Ot(n^{1.5}/p)$ for two rounds of adaptivity.
\section{Technical Overview}
We provide a technical overview of our algorithms, starting with our main contribution, the non-adaptive algorithms.

\subsection{The Non-adaptive Algorithm}

A non-adaptive algorithm must preselect a set of queries $Q$ such that, with high probability, the realized queried edges $Q_p$ allow it to output a maximal matching of the entire realized subgraph $G_p$.
Importantly, merely knowing that $Q_p$ contains such a maximal matching of $G_p$ is not sufficient.
For example, consider the case where $G$ is a path of length four with edges $e_1, e_2, e_3,$ and $e_4$ (in that order).
Suppose that $Q_p = \{e_2, e_3\}$ and two possible scenarios where $G_p$ is equal to $\{e_1, e_2, e_3\}$ or $\{e_2, e_3, e_4\}$.
In both cases, $Q_p$ contains a maximal matching of $G_p$.
However, from the queried edges alone, the algorithm cannot distinguish between the two scenarios and therefore cannot decide which $e_2$ or $e_3$ to output.
Hence, a query set must satisfy stronger properties than simply ensuring that $Q_p$ contains a maximal matching of $G_p$.

To ensure maximality, the algorithm must meet the following requirement:
For every edge $(u, v)$, with high probability, the algorithm must either query $(u, v)$ or match one of $u$ and $v$ to another vertex.
Otherwise, in case $(u, v)$ is realized and not queried, there is a non-negligible probability that $u$ and $v$ are both unmatched, violating maximality.
Since the query set $Q$ must be sparse, many edges are unqueried.
For these edges, the algorithm must instead guarantee that at least one endpoint is matched.
Achieving this simultaneously for many pairs is especially challenging in the non-adaptive setting, where the query set is fixed without any knowledge of the realized subgraph.

To address this challenge, we take a more rigid approach:
Our algorithms identify a set of vertices $S$ and a subgraph $H$ such that, with high probability, $H_p$ includes a matching that saturates $S$.
The algorithm queries all edges of $H$ plus any edges not adjacent to $S$, i.e., $Q = E(H) \cup E(G \setminus S)$.
We can then obtain a maximal matching by first choosing a matching that saturates $S$ from $H_p$, removing its vertices, and computing a maximal matching with respect to the remaining realized queried edges.
To achieve a low query complexity, one must choose $S$ and $H$ such that both $H$ and $G \setminus S$ are sparse.

\paragraph{$\bm{\widetilde{O}(n^{3/2}/\sqrt{p})}$ Queries in Polynomial Time.}
We take $H$ to be an \emph{edge-degree-constrained subgraphs (EDCS)} \cite{BernsteinS15}.
For any edge $(u, v)$, define its edge degree in $H$ as the sum of the endpoint degrees, $\deg_H(u, v) = \deg_H(u) + \deg_H(v)$.
Given parameters $\beta^+ \geq \beta^- \geq 0$, a subgraph $H \subseteq G$ is an $\EDCS(G, \beta^+, \beta^-)$ if it satisfies the following:
\begin{enumerate}
    \item[(1)] the $H$-degree of any edge $e \in E(H)$ is at most $\beta^+$, and
    \item[(2)] the $H$-degree of any edge $e \notin E(H)$ is at least $\beta^-$.
\end{enumerate}
We take $\beta^+ = 2\beta = \Theta(\sqrt{n \log(n) /p})$ and $\beta^- = 2\beta - 1$, and let $H$ be an $\EDCS(G, \beta^+, \beta^-)$.
We define the high-degree vertices
$$ V_h=\{v\in V\mid \deg_H(v)\geq \beta\}, $$
choose an arbitrary set of \emph{corrupted} vertices $C\subseteq V_h$ of size at most $2\beta$, and set $S=V_h\setminus C$.

In terms of query complexity, note that the maximum degree in $H$ is $O(\beta)$. Therefore, $\card{E(H)} = O(n\beta)$.
Now consider an edge $e$ not adjacent to $S$. Either $e$ is adjacent to $C$, or $e$ is not adjacent to $V_h$.
The number of edges in the first group is at most $n\card{C} = O(n\beta)$.
For an edge $e$ not adjacent to $V_h$, the edge degree is at most $2\beta - 2 < \beta^-$. Therefore, by the second property of EDCS, we must have that $e \in E(H)$.
Hence, such edges has already been accounted for in $H$, and the total number of queried edges is $O(n\beta) = \widetilde{O}(n^{3/2}/\sqrt{p})$.

It remains to prove the main guarantee, namely that with high probability, $H_p$ contains a matching that saturates $S$.
It can be shown that it suffices to saturate the non-corrupted high-degree vertices on each side of the bipartition, e.g., $V_h^L = V_h \cap L$ where $L$ denotes the vertices on the left side.
By the first property of EDCS, any neighbor $v \in N_H(V_h^L)$, can have an $H$-degree of at most $\beta$.
Select $\beta$ arbitrary vertices $C^L \subseteq V_h^L$, and add \enquote{fake} edges between $C^L$ and $N_H(V_h^L)$ so that every vertex in $N_H(V_h^L)$ has a degree of exactly $\beta$, hence corrupting the vertices in $C^L$. We then show that in this augmented graph, every vertex of $V_h^L$ can be saturated using the realized edges. The main guarantee follows from ignoring the corrupted vertices.

Therefore, it suffices to consider a bipartite graph $G = (L \cup R, E)$, in which every vertex in $L$ has degree at least $\beta$, and every vertex in $R$ has degree exactly $\beta$, and show that, with high probability, the realized subgraph $G_p$ contains a matching that saturates $L$. 
To do so, we follow the approach of \citet*{GoelKK10}, and extend their result for perfect matchings in regular bipartite graphs to our case.
The proof is similar to theirs, but we include it here for completeness, as it will be useful for comparison with our other algorithms.

We begin by decomposing the graph into blocks $V_i = L_i \cup R_i$. Then, we show that the realized edges inside each block $G_i = G[V_i]$ are enough to saturate $L_i$.
To do so, we let $\kappa = \Theta(\log(n) / p)$, and repeatedly select an inclusion-wise minimal vertex set $V_i$ with at most $2\kappa$ outgoing edges, and remove it from the graph. 
Such a decomposition has two properties: (1) The minimum cut inside each block $G_i$ is at least $\kappa$, and (2) the number of blocks is at most $\frac{n}{\beta}$ and hence the number of edges between blocks is at most $\frac{n}{\beta}\cdot 2\kappa$.

To show that, for each block $G[V_i]$, the realized subgraph contains a matching that saturates $L_i$, we show that no Hall witness survives.
That is, for any $(A, B)$ such that $A \subseteq L_i$, $B \subseteq R_i$, and $\card{A} > \card{B}$, at least one edge between in $E[A, R_i \setminus B]$ is realized.
We refer to $E[A, R_i \setminus B]$ as the edge set of the witness.
A witness $(A, B)$ is mapped to a corresponding cut $\delta_{G[V_i]}(A \cup B)$.
It can be shown that the corresponding cut has at most twice as many edges as the witness edge set. 
Since $G[V_i]$ as a minimum cut of at least $\kappa$, this allows us to bound the number of witnesses of size $c\kappa$ by $O(n^{4c})$, by a theorem of \citet*{KargerS96}, and to bound the probability that the witness survives by $(1 - p)^{c\kappa}$, where $c \geq \frac{1}{2}$.
Putting the two together, we can take a union over all witnesses to show that no witness survives with high probability.

It is instructive to examine the exact step that forces $\beta = \Omega(\sqrt{n\log (n)/p})$.
To bound the size of the corresponding cut $\delta_{G[V_i]}(A \cup B)$, observe that 
$$\card{\delta_{G_i}(A \cup B)} = \card{E[L_i \setminus A, B]} + \card{E[A, R_i \setminus B]},$$
where $\delta_{G_i}(A \cup B)$ denotes the edges of the cut.
Then, it suffices to prove that $$\card{E[L_i \setminus A, B]} \leq \card{E[A, R_i \setminus B]}.$$
If every vertex in $L_i$ had a degree of at least $\beta$ and every vertex in $R_i$ had a degree exactly equal to $\beta$, then this would follow directly from degree counting and the fact that $\card{A}>\card{B}$.
However, although this property holds for the original graph, it does not hold for the subgraphs induced inside each block.
That is, the edges going between the blocks distort the degrees inside the blocks.
To ensure that the inequality holds despite this distortion, the number of edges leaving can be at most a fraction of the degree $\beta$, meaning $\frac{n}{\beta}\cdot2\kappa = O(\beta)$ and hence $\beta = \Omega(\sqrt{n\log (n)/p}).$

\paragraph{$\bm{O(n \log^2(n)/p)}$ Queries.}
This algorithm avoids the above barrier by using $d$-regular subgraphs, which provide a much stronger \enquote{base} than EDCS.
In step $i$, the algorithm extracts a $d$-regular subgraph $G'_i$ from the current residual graph, where $d = \Theta(\frac{\log n}{p})$, and then extracts a \emph{strong block} $C$ from $G'_i$, which is an inclusion-wise minimal vertex set with at most $2\kappa = \Theta(d)$ outgoing edges.
We show that strong blocks satisfy a key property that distinguishes them from the blocks in the EDCS argument:
With high probability, the realized subgraph $(G'_i)_p[C_i]$ contains a perfect matching.
In particular, \emph{both} sides of the block are fully matched, allowing us to ignore the entire block after we remove it and move on.
We remark that the same is not true about the regular subgraph itself, meaning $(G'_i)_p$ is not guaranteed to have a perfect matching unless $d = \Omega(\sqrt{n \log(n) / p})$ \cite{GoelKK10}.

Once the residual graph contains no more $d$-regular subgraphs, the algorithm halts and queries: (1) all edges in the residual graph, and (2) the edges of each block $G'_i[C_i]$.
For the query complexity, the number of edges in the residual graph is at most $O(nd \log (n/d)) = O(n\log^2(n)/p)$ since it contains no more $d$-regular subgraphs \cite{ChakrabortiJMM26},\footnote{We remark that a weaker upper bound of $O(n d^2 \log n)$ for the number of residual edges \cite{Pyber85} suffices for our application, at the cost of an additional $d = O(\log (n)/p)$ factor in the query complexity. } while the blocks contain at most $d \sum_i{\card{C_i}} \leq nd = O(n \log(n)/p) $ edges.
Finally, letting $S=\bigcup_i C_i$ and $H=\bigcup_i G'_i[C_i]$, with high probability, $H_p$ contains a matching that saturates $S$, while the residual graph is exactly $G \setminus S$ and is queried in its entirety.
Thus, the general framework described above yields a maximal matching.

The perfect-matching guarantee relies on two properties of the strong blocks:
(1) the induced subgraph $G'_i[C_i]$ has a minimum cut of at least $\kappa = \Omega(d)$, and
(2) $C_i$ is balanced, meaning that it contains an equal number of vertices from the two sides of the graph.
The second property follows from a degree counting argument and crucially relies on the $d$-regularity of $G'_i$.
The two are then used to argue that the cut $\delta_{G'_i[C_i]}(A \cup B)$ corresponding to the witness $(A, B)$ has at most twice as many edges as $E[A, R_i \setminus B]$.
Then, we can bound the number of witnesses and the probability that any of them survives to show that $(G'_i)_p[C_i]$ contains a perfect matching with high probability.

\paragraph{$\bm{O(n\log(n)/p)}$ Queries for Regular Graphs in Polynomial Time.} 
This algorithm avoids the discussed barrier through a more careful treatment of the edges between the blocks.
Given a $d$-regular graph, if $d = O(\log(n) / p)$, the algorithm can simply query every edge and return a maximal matching from the realized subset.
Therefore, without loss of generality, we can assume $d = \Omega(\log(n) / p)$.
The algorithm decomposes the graph into blocks by repeatedly selecting an inclusion-wise minimal vertex set with at most $2\kappa$ outgoing edges, where $2\kappa = \Theta(d)$.
We show that in such a decomposition, there are at most $O(n)$ edges between different blocks.

In contrast with the EDCS-based decomposition, where the total number of inter-block edges had to be $O(d)$, here the number can be much larger, hence significantly distorting the degrees inside each block.
As a result, a witness $(A, B)$ could be potentially mapped to a cut far larger than twice its edge set $E[A, R_i \setminus B]$.
This prevents us from bounding the number of witnesses based on their size.

To address this challenge, we introduce \emph{ports}.
For a vertex $v$ in block $V_i$, we define its \emph{deficiency} $$b(v) = d - \deg_{G[V_i]}(v),$$ which is the number of edges it has to other blocks.
To handle large deficiencies, we let each vertex $v$ be a port with probability $\pi(v) = \min(1, \rho b(v))$, where $\rho = \Theta(\frac{\log(n)}{d})$.
Then, the algorithm queries: (1) all the edges adjacent to the ports deterministically, and (2) every remaining edge independently with probability $q = \Theta(\frac{\log n}{pd})$.

To ensure maximality, we show that the realized queried edges in each block $Q_p[V_i]$ contain a matching that saturates all the non-port vertices $V_i \setminus P$.
To do so, it suffices to prove that, with high probability, for every witness $(A, B)$, either the witness does not survive, meaning $Q_p$ has an edge between $A$ and $R_i \setminus B$, or a vertex of $A$ is selected as a port.
On a high level, the proof argues that given a witness $(A, B)$, if the corresponding cut $\delta_{G[V_i]}(A \cup B)$ has more than twice as many edges as $E[A, R_i \setminus B]$, then the deficiency $b(A) = \sum_{v \in A} b(v)$ must be large.
As a result, there is a larger probability that $A$ contains a port, in which case we are satisfied.
More specifically, rather than bounding the probability of success by
$$
(1 - \rho)^{\card{E[A, R_i \setminus B]}} \leq e^{-\rho \card{E[A, R_i \setminus B]}},
$$
where $\rho = pq$ is the probability that an edge is both queried and realized, we can instead bound it by
$$
e^{-\rho (\card{E[A, R_i \setminus B]} + b(A))},
$$
and then show that indeed the corresponding cut size $\card{\delta_{G[V_i]}(A \cup B)}$ is at most twice as large as $\card{E[A, R_i \setminus B]} + b(A)$.

For the query complexity, we note that the number of ports is at most $\rho b(V)$ in expectation, where $b(V) = \sum_v b(v)$.
Recall that the number of inter-block edges is $O(n)$, and therefore $b(V)$ can also be bounded by $O(n)$.
Hence, the number of edges adjacent to the ports is at most $\rho b(V) \cdot d = O(n \log n)$ in expectation. Essentially, this algorithm differs from the EDCS-based algorithm by allowing a much larger number of edges between the blocks, and then separately handling the high-deficiency vertices.
The remaining edges are queried with probability $q$. Therefore, there are at most $q \cdot nd = O(n \log(n) / p)$ of them in expectation.
It can be shown that both bounds also hold with high probability.

\subsection{Simple Approaches for Adaptive Algorithms}
We examine two simple strategies that yield non-trivial algorithms in the adaptive case.
The algorithms are stated slightly differently from their formal version.

\paragraph{Near-optimal Query Complexity.}
The first approach relies on repeatedly querying a subgraph that will produce a large realized matching and removing the matched vertices from the graph.
That is, the algorithm starts with $G_1 = G$.
For each round $i$, the algorithm produces a subgraph $\mc{G}_i \subseteq G_i$ by simulating the realization process, i.e., including each edge of $G_i$ in $\mc{G}_i$ independently with probability $p$.
Then a maximum matching $M_i$ of $\mc{G}_i$ is chosen and queried.
When the realized edges $M_i' = E(G_p) \cap M_i$ are revealed to the algorithm, the vertices matched by $M'_i$ are removed from the graph along with all the edges of $M_i$ (realized or otherwise).
This process is repeated until there are no edges left in the graph, at which point the algorithm returns $M' = \cup_i M_i'$. 
Observe that this is a maximal matching in $G_p$ since all the edges have been removed from the graph,
and an edge is removed from the graph only if it has been queried or an adjacent edge has been added to $G'$.

To analyze the expected number of queries, for each graph $G_i$, we define $\ol{M}(G_i)$, which is the expected size of the maximum matching in the realized subgraph of $G_i$; i.e., $\ol{M}(G_i) \coloneqq \E_{\mc{G}_i}[\card{\MM(\mc{G}_i)}]$ where $\MM(H)$ denotes a maximum matching of $H$.
We show that, as a result of querying $M_i$ and removing the matched vertices, $\ol{M}(G_i)$ drops in expectation by $\E[\card{M_i'}]$.
On the other hand, $\E[\card{M_i'}] = p\cdot \E[\card{M_i}]$, and $M_i$ is produced by simulating the realization process, and therefore has an expected size of $\ol{M}(G_i)$.
Putting everything together, in each round, the algorithm makes $\ol{M}(G_i)$ queries in expectation, and the expected size of the maximum matching in the realization of the graph in the next iteration drops by a factor of $(1 - p)$; i.e., $\ol{M}(G_{i+1}) \le (1-p) \ol{M}(G_{i})$.
Therefore, the algorithm makes a total of $O(n / p)$ queries in expectation in $O(\log(n) / p)$ rounds.

\paragraph{Round-Query Tradeoff.}
The second approach involves sparsifying the graph iteratively using sampling and a greedy algorithm.
Take a parameter $0 < \epsilon < 1$ and let $\alpha = n^\epsilon$.
The goal is to decrease the maximum degree by a factor of $\alpha$ each round until the graph is empty.
During the $i$-th round, the edges are sampled and queried with probability $q_i = \Ot(\frac{\alpha}{p \Delta_i})$,
where $\Delta_i$ denotes the maximum degree in the remaining graph.
Then, the algorithm iterates over the vertices in arbitrary order.
For each vertex $u$, if there is a sampled edge $(u, v)$ which is also realized and $v$ has not already been matched, then $(u, v)$ is added to the output matching.
The matched vertices are removed from the graph along with all the queried edges.
It can be seen, similarly to the previous algorithm, that this method yields a maximal matching once the remaining graph has no edges.

To analyze the adaptivity and the query complexity of the algorithm, consider any round $i$ with sampling probability $q_i$, and a vertex $u$ that is being considered.
If the number of unmatched neighbors of $u$ is larger than $\Omegat( 1/(p q_i) )$, then one of the corresponding edges is sampled (queried) and realized, with high probability.
Therefore, after $u$ is considered, it is either matched and removed from the graph, or its degree is at most $\Ot(1 / (p q_i)) = O(\Delta_i / \alpha)$.
That is, the maximum degree decreases by a factor of $\alpha$ each round, and hence it takes at most $O(\log_{\alpha} n) = O(1/\epsilon)$ rounds until the remaining graph is empty and the algorithm terminates.
During each round, by the choice of the sampling probability $q_i = O(\frac{\alpha}{p \Delta_i} )$, the number of sampled edges per vertex is at most $\Ot(\alpha)$.
Putting everything together, the algorithm uses $O(1/\epsilon)$ rounds of adaptivity, with $O(\alpha n) = O(n^{1 + \epsilon})$ queries per round.

\paragraph{Paper Organization.}
\cref{sec:prelims} defines the notations and states the relevant lemmas.
The non-adaptive algorithms are presented in \cref{sec:na,sec:na-nlogn,sec:na-regular-nlogn},
and the adaptive algorithms are presented in \cref{section:log-n-adpative,sec:tradeoff},

\section{Preliminaries} \label{sec:prelims}

\paragraph{Notation.}

In a graph $G = (V, E)$, for a vertex set $S \subseteq V$, the induced subgraph $G[S]$ is defined as the graph whose vertex set is $S$ and whose edge set consists of all edges of $G$ that have both endpoints in $S$.
For two disjoint vertex sets $S, T \subseteq V$, we use $E[S, T]$ to denote the set of edges between them,
and $\delta_G(S)$ is used to denote $E[S, \overline{S}]$, i.e.\ the set of outgoing edges of $S$.
Throughout the paper, we occasionally abuse notation by identifying a subgraph $H \subseteq G$ and its edge set $E(H)$ as the same.

A matching is a subset of edges $M \subseteq E$ such that no two edges share an endpoint.
We use $\MM(G)$ to denote the edges of an arbitrary maximum matching in $G$, and $\mu(G)$ to denote its size.
A matching $M$ is maximal if it is contained in no larger matching, i.e.\ if every edge $e \in E$ is adjacent to an edge of $M$.
We say a matching \emph{saturates} or \emph{covers} a set of vertices $S$ when $S \subseteq V(M)$, i.e.\ every vertex of $S$ is matched in $M$.

In the context of stochastic matching, we use $G_p$ to refer to the realized subset of $G$, and for an edge set $X \subseteq E(G)$, we use $X_p$ to denote the realized part $X \cap E(G_p)$. $Q$ and $Q_p$ are used to denote the set of queried edges, and the set of realized queried edges, respectively. Additionally, we define $\overline{M}(X) := \E[\mu(X_p)]$, i.e.\ the expected size of the maximum matching within the realized subset of edges $X$.

\paragraph{Background on Matchings.}
We recall the well-known Hall’s Theorem~\cite{Hall35}.
\begin{theorem}[Hall’s Theorem~\cite{Hall35}] \label{thm:hall}
    Let $G(L \cup R, E)$ be a bipartite graph such that for every $S \subseteq L$, it holds $\card{N(S)} \geq \card{S}$. Then, there exists a matching $M \subseteq E$ that saturates $L$.
\end{theorem}

When discussing the saturation of $L$ by a matching in some subgraph $H \subseteq G$ (e.g.\ for $H = Q_p$),
we refer to a pair of vertex sets $A \subseteq L$ and $B \subseteq R$ with $\card{A} > \card{B}$ as a left-Hall witness.
The associated edge set is defined as $E_G[A, \overline{B}]$.
We say the Hall witness has survived if none of the associated edges appear in $E(H)$, i.e.\ if $E_H[A, \overline{B}] = \emptyset$.
Hall's Theorem states that if no left-Hall witness survives, then $H$ contains a matching that saturates $L$.

We also state an auxiliary claim regarding matchings here:
\begin{claim} \label{clm:saturate-both}
    Let $G(L \cup R, E)$ be a bipartite graph, and take two vertex sets $A \subseteq L$ and $B \subseteq R$. If there exists a matching that saturates $A$ and one that saturates $B$, then there is a matching that saturates all of $A \cup B$ simultaneously.
\end{claim}
\begin{proof}
    Take a matching $M_A$ that saturates $A$ and a matching $M_B$ that saturates $B$.
    Assume without loss of generality that $V(M_A) \cap L = A$ and $V(M_B) \cap R = B$.
    We construct the desired matching $M$ that saturates both $A$ and $B$.

    First, we add the edges in $M_A \cap M_B$ to $M$.
    Then, we consider the connected components in the symmetric difference $M_A \oplus M_B$.
    The goal is to add some of the edges from each component to $M$ with the property that it covers all the vertices of both $A$ and $B$ in that component.
    For every component $C$ that is a cycle, we add $C \cap M_A$ to $M$.
    This satisfies the property since $C \cap M_A$ covers all the vertices of $C$.
    
    For every component $P$ that is a path of odd length,
    if the path starts with an edge of $M_A$ (resp.\ $M_B$), we add $P \cap M_A$ (resp.\ $P \cap M_B$) to $M$.
    The property is satisfied as $P$ starts and ends with the same type of edge, and as a result, the added edges cover all the vertices of $P$.
    Finally, for a component $P$ that is a path of even length, if the start and end vertices are in $L$, we add $P \cap M_A$ to $M$.
    Since $P$ has an even length, the start and end edges of the path must come from different matchings, i.e., one from $M_A$ and one from $M_B$.
    The vertex at the $M_B$-end is not in $A$, since otherwise it must have an edge in $M_A$ that continues the path from that vertex, which contradicts the choice of $P$ as a connected component.
    Note that $P \cap M_A$ covers every vertex of $P$ except the one at the $M_B$-end.
    Therefore, $P \cap M_A$ covers both $V(P) \cap A$ and $V(P) \cap B$ as desired.
    The case where the start and end vertices are in $R$ can be handled similarly.

    The final matching $M$ obtained from this construction saturates both $A$ and $B$, which concludes the proof.
\end{proof}

Finally, we define edge degree constrained subgraphs (EDCS) due to \citet*{BernsteinS15}.

\begin{definition}[EDCS, \cite{BernsteinS15}] \label{def:edcs}
    Take a graph $G = (V, E)$. A subgraph $H \subseteq G$ is an $\EDCS(G, \beta^+, \beta^-)$ if the following conditions are satisfied:
    \begin{enumerate}
        \item for every edge $(u, v) \in H$, it holds $\deg_H(u) + \deg_H(v) \leq \beta^+$, and \label{item:edcs-1}
        \item for every edge $(u, v) \in E \setminus H$, it holds $\deg_H(u) + \deg_H(v) \geq \beta^-$. \label{item:edcs-2}
    \end{enumerate}
\end{definition}

\begin{claim}[\cite{BernsteinS15}]
    For integer parameters $\beta^+ > \beta^- \geq 0$, any graph $G$ includes an $\EDCS(G, \beta^+, \beta^-)$, and one can be found in polynomial time.
\end{claim}

\paragraph{Number of Small Cuts.}
In a graph $G = (V, E)$, a cut is a partition of $V$ into two disjoint subsets $S \subseteq V$ and $\overline{S} = V \setminus S$. The edges corresponding to the cut are those with exactly one endpoint in $S$. 
We use the following lemma, due to \citet*{KargerS96}, which bounds the number of small cuts in a graph.

\begin{lemma}[\cite{KargerS96}] \label{lem:number-of-minimal-cuts}
    An $\alpha$-minimal cut is a cut of value within a multiplicative factor of $\alpha$ of the minimum.
    In any graph, the number of $\alpha$-minimal cuts is $O\left(n^{2\alpha}\right)$.
\end{lemma}

We remark that a cut, as defined in \cite{KargerS96}, refers to a vertex-set pair $(S, V \setminus S)$, and not to the set of edges between $S$ and $V \setminus S$. This distinction will be important when mapping Hall witnesses to cuts.

\section{\texorpdfstring{An Efficient Non-adaptive Algorithm for Bipartite Graphs: \\$\bm{\Ot(\naqc)}$ Queries}
{An Efficient Non-adaptive Algorithm for Bipartite Graphs: O~(n^1.5/sqrt(p)) Queries}} \label{sec:na}
\newcommand{\betavalue}{\ceil{\sqrt{\frac{50 n\log n}{\log 1/(1-p)}}}}

This section is devoted to our non-adaptive algorithm for the problem on bipartite graphs.
\TheoremNA*

First, we define high and low-degree vertices with respect to an EDCS. Let $G = (L \cup R, E)$ be a bipartite graph.
Let $H$ be an $\EDCS(G, \beta^+, \beta^-)$, where $\beta^- \leq \beta^+ - 1$.
Let $V_l$ denote the set of low-degree vertices: 
\begin{align*}
    V_l := \left\{v \mid \deg_H(v) < \frac{\beta^-}{2} \right\},
\end{align*}
and $V_l^L$ and $V_l^R$ denote its intersection with the sides $L$ and $R$. Then, $V_h = V \setminus V_l$ is defined as the high-degree vertices:
\begin{align*}
    V_h := \left\{v \mid \deg_H(v) \geq \frac{\beta^-}{2} \right\},   
\end{align*}
and similarly $V_h^L$ and $V_h^R$ denote its intersections with the sides $L$ and $R$. Note that $V_h$ and $V_l$ partition $V$.

Based on these notations, the algorithm operates as follows:
(1) It computes a subgragh $H \subseteq G$ which is an $\EDCS(G, 2\beta, 2\beta - 1)$ for an integer $\beta = \Theta\left(\betavalue\right)$.
(2) It designates a set of \emph{corrupted} vertices $C \subseteq V_h$ of size at most $2\beta$. 
(3) It queries $H$ and all the edges not adjacent to $V_h \setminus C$.\footnote{The only edges that may be  neither in $H$ nor adjacent to $V_h \setminus C$ are the edges adjacent to $C$, due to the second property of EDCS. Therefore, this step could be rephrased as querying all edges adjacent to $C$ that are not in $H$.}
(4) The final matching is the union of $M_h$, a matching from $H_p$ that saturates all the vertices of $V_h \setminus C$, and $M_l$, a maximal matching in the remaining graph $G_p \setminus V(M_h)$ (note that all the edges of $G_p \setminus V(M_h)$ have been queried).
For a more formal statement, see \cref{alg:non-adaptive-nsqrtn}.

\begin{algorithm}
\caption{Maximal matching for bipartite graph using $\Ot(\naqc)$ non-adaptive queries, and polynomial time} \label{alg:non-adaptive-nsqrtn}

    \textbf{Input:} 
    Bipartite graph $G = (V, E)$ with $V = L \cup R$

    $\beta \gets \ceil{\sqrt{\frac{50 n\log n}{\log 1/(1-p)}}}, \quad H \gets \EDCS(G, 2\beta, 2\beta - 1)$

    Let $V_l$ and $V_h$ be vertices with $H$-degree lower and higher than $(2\beta - 1) / 2$, and let $V_l^L$, $V_l^R$, $V_h^L$, and $V_h^R$ denote their intersection with $L$ and $R$

    Let $C^L$ be an arbitrary subset of $V_h^L$ of size $\min(\beta, \card{V_h^L})$, take $C^R$ similarly, and $C = C^L \cup C^R$

    Query $H$ and all the edges in $G \setminus ({V_h \setminus C})$. \label{step:algna-query}

    Compute a matching $M_h \subseteq H_p$ that saturates $V_h \setminus C$
    \label{step:algna-mh}

    Compute a maximal matching $M_l$ w.r.t.\ edges $G_p \setminus V(M_h)$ \tcp*{all edges of $G \setminus V(M_h)$ are queried}

    \Return{$M_h \cup M_l$}
\end{algorithm}
 
A key ingredient in the analysis is the following \cref{clm:almost-perfect-matching}. It is stated in terms of a degree parameter $d$, which is larger than $\beta$. The reader may regard $d$ as equal to $\beta$ for simplicity. The proof is deferred to the end of the section.

\begin{lemma} \label{clm:almost-perfect-matching}
    For $d = \Omega\left(\sqrt{n \log (n)/p}\right)$ (more precisely, $d \geq \beta$), let $G = (L \cup R, E)$ be a bipartite graph such that the vertices in $L$ have a degree of at least $d$, and the vertices in $R$ have a degree of at most $d$, and let $G_p \subseteq G$ include each edge independently with probability $p$.
    Then, for any vertex set $C \subseteq L$ with $\card{C} \geq d$, with high probability, $G_p$ has a matching that saturates $L \setminus C$.
\end{lemma}

Assuming the claim, we prove correctness and analyze the number of queries for \cref{alg:non-adaptive-nsqrtn} in \cref{clm:algna-saturates,clm:algna-number-of-queries,clm:algna-correctness}.
The following claim states that the desired matching $M_h$ exists in step \ref{step:algna-mh} of~\cref{alg:non-adaptive-nsqrtn}. That is, $H_p$ contains a matching that saturates $V_h \setminus C$.

\begin{claim} \label{clm:algna-saturates}
    With high probability, $H_p$ includes a matching that saturates $V_h \setminus C$.
\end{claim}

\begin{proof}
    First, we prove that, with high probability, $H_p$ includes a matching saturating $V_h^L \setminus C^L$.
    The claim can be similarly proven for $V_h^R \setminus C^R$. Then, combining the two using \cref{clm:saturate-both}, we can conclude that, with high probability, $H_p$ includes a matching saturating both $V_h^L \setminus C^L$ and $V_h^R \setminus C^R$ at the same time, i.e.\ a matching that saturates $V_h \setminus C$. This completes the proof.

    To see the claim holds for $V_h^L \setminus C^L$, one can directly invoke \cref{clm:almost-perfect-matching}.
    Consider the induced subgraph $H' = H[V_h^L, R]$, i.e.\ the subgraph including the edges adjacent to the high-degree vertices on the left.
    On the left side, every vertex $u \in V_h^L$ has a degree of at least $d_H(u) \geq \beta$ by definition of $V_h^L$.
    On the right side, every vertex $v \in R$ has a degree of at most $d_H(v) \leq \beta$. This follows from the first condition of EDCS (\cref{def:edcs}, \eqref{item:edcs-1}). Since if $v$ is not isolated in $H'$, then it must have a neighbor in $u \in V_h^L$ which has a degree of at least $\beta$, and it holds $d_H(u) + d_H(v) \leq 2\beta$.
    Therefore, $H'$ satisfies the conditions of \cref{clm:almost-perfect-matching} with parameter $d = \beta$,
    and hence $H'_p = H_p \cap H'$ has matching that saturates $V_h^L \setminus C^L$ with high probability.
\end{proof}

\begin{claim} \label{clm:algna-number-of-queries}
    \cref{alg:non-adaptive-nsqrtn} queries at most $O(n\beta) = O\left(n\betavalue\right) = \Ot(\naqc)$ edges.
\end{claim}
\begin{proof}
    Two types of edges are queried: those in $H$ and those in $G \setminus (V_h \setminus C)$ (see \cref{alg:non-adaptive-nsqrtn}, step \ref{step:algna-query}).
    There are at most $2n\beta$ edges since, by the first condition of EDCS (\cref{def:edcs}, \eqref{item:edcs-1}), the maximum degree in $H$ is at most $4\beta$.

    Now, consider the edges of $G \setminus (V_h \setminus C)$, i.e., the edges not adjacent to $V_h \setminus C$.
    Some of these edges are adjacent to $C$, of which there are at most $n\card{C} \leq O(n\beta)$.
    Any other edges must be between the vertices of $V_l$.
    However, all edges between low-degree vertices must appear in $H$ due to the second condition of EDCS (\cref{def:edcs}, \eqref{item:edcs-2}), i.e.\ if there is an edge $(u, v) \in G$ with $\deg_H(u) < \beta$ and $\deg_H(v) < \beta$, then $(u, v) \in H$.
    Therefore, all these edges have been already accounted for in $H$, and the total number of queries is $O(n \beta)$, which concludes the proof.
\end{proof}

\begin{claim} \label{clm:algna-correctness}
    With high probability, \cref{alg:non-adaptive-nsqrtn} returns a maximal matching of $G_p$.
\end{claim}

\begin{proof}
    First, note that $M_h$ is a matching in $H_p$, and $M_l$ is a maximal matching w.r.t.\ realized edges that are not adjacent $M_h$.
    Therefore, the returned edge set $M_h \cup M_l$ is a valid matching in the realized edges.

    To show that, with high probability, $M_h \cup M_l$ is maximal in $G_p$, take an edge $(u, v) \in G_p$.
    If $u \in V_h \setminus C$ (or $v \in V_h \setminus C$ resp.), then by \cref{clm:almost-perfect-matching}, $u$ (resp.\ $v$) is matched in $M_h$ with high probability.
    Otherwise, it holds $(u, v) \in G_p \setminus V(M_H)$,
    and since $M_l$ is a maximal matching for $G_p \setminus V(M_H)$, either $u$ or $v$ must be matched in $M_l$.
    Therefore, $M_h \cup M_l$ is maximal with high probability which concludes the proof.
\end{proof}

The remainder of the section is devoted to the proof of \cref{clm:almost-perfect-matching}.
First, we prove the following auxiliary claim.

\begin{claim} \label{clm:perfect-matching}
    For $d = \Omega\left(\sqrt{n \log (n)/p}\right)$ (more precisely, $d \geq \beta$), let $G = (L \cup R, E)$ be a bipartite graph such that each vertex in $L$ has a degree of at least $d$ and each vertex in $R$ has a degree equal to $d$, and let $G_p \subseteq G$ include each edge independently with probability $p$. Then, $G_p$ has a matching that saturates $L$ with high probability.
\end{claim}

The proof follows the scheme of \cite{GoelKK10}, where they prove the statement for $d$-regular bipartite graphs. The changes in the proof are due to the imbalance of degree between the vertices on the left and the right. 
First, the vertices are partitioned into disjoint sets such that the min-cut size in each induced graph is at least $\kappa = 12\frac{\log n}{\log1/(1-p)}$, and there are at most $d/2$ edges between different parts.
Then, inside each part, each left-Hall witness $(A, B)$ is mapped to the cut $\delta(A \cup B)$ which has at most twice as many edges.
As a result, we can derive: $(i)$ Each Hall witness has at least $\kappa / 2$ edges. Therefore, a Hall witness with $c \kappa$ edges survives with probability $(1 - p)^{c\kappa} \leq \poly(1/n)$.
$(ii)$ The number of Hall witnesses with at most $c\kappa$ edges is bounded by $n^{4c \kappa}$.
Putting the two together, we can take a union bound to show that, with high probability, no left-Hall witness survives, and there is a matching that saturates $L$.

\begin{lemma} \label{clm:decomp}
    There exists a decomposition of $V = L \cup R$ into disjoint parts $\{L_i \cup R_i\}_i$ such that:
    \begin{enumerate}
        \item The min-cut in the induced subgraph $G_i = G[L_i\cup R_i]$ has a size of at least $\kappa$, and \label{item:decomp-large-min-cut}
        \item the number of edges going between different sets is at most $\frac{n}{d}\cdot 2\kappa \leq \frac{d}{2}$.
        \label{item:decomp-few-edges-between}
    \end{enumerate}
\end{lemma}
\begin{proof}
    We prove the partition can be constructed as follows:
    To construct the $i$-th part of the decomposition, let $K_i$ be the graph induced by the vertices that have not yet been assigned to a partition.
    Then, let the $i$-th part $V_i = L_i \cup R_i$ (with $L_i = V_i \cap L$ and $R_i = V_i \cap R$) be the smallest vertex set in $K_i$ such that $\card{\delta_{K_i}(L_i \cup R_i)} \leq 2\kappa$.
    That is, the smallest vertex that has at most $2 \kappa$ outgoing edges in $K_i$.

    First, we show \eqref{item:decomp-large-min-cut}: Every induced subgraph $G_i = G[L_i \cup R_i]$ has a min-cut of size at least $\kappa$.
    To see this, assume for the sake of contradiction there exists a cut $(S, T)$ in $G_i$ with fewer than $\kappa$ edges.
    To obtain the contradiction, we obtain a set (either $S$ or $T$) which is smaller than $V_i$ and has at most $2 \kappa$ outgoing edges in $K_i$.
    Observe that the outgoing edges of $V_i$ can be divided into two groups: the ones adjacent to $S$, and the ones adjacent to $T$. That is:
    \begin{align*}
        \card{E[S, V(K_i) \setminus V_i]} + \card{E[T, V(K_i)} \setminus V_i] = \card{\delta_{K_i}(V_i)} \leq 2\kappa.
    \end{align*}
    Therefore, we can assume without loss of generality that $E[S, V(K_i) \setminus V_i] \leq \kappa$.
    Then, $S$ is the desired set.
    The outgoing edges of $S$ can be divided into to parts: the ones adjacent to $T$, of which there are at most $\kappa$ by the choice of the cut $(S, T)$;
    and the ones not adjacent to $T$, of which there are at most $\kappa$ by the previous argument.
    That is,
    \begin{align*}
        \card{\delta_{K_i}(S)} = \card{E[S, T]} + \card{E[S, V(K_i)\setminus T]} \leq 2\kappa.
    \end{align*}
    Hence, $S \subsetneq V_i$ is a smaller subset with at most $2\kappa$ outgoing edges in $K_i$ which is a contradiction,
    and it follows $G_i$ has no cut $(S, T)$ with fewer than $\kappa$ edges.

    Now, we prove \eqref{item:decomp-few-edges-between}.
    By construction, each set $V_i$ has at most $2\kappa$ outgoing edges in the remaining graph $K_i$.
    Therefore, it suffices to show there are at most $\frac{n}{d}$ parts in the decomposition.
    To do so, we show that each part has at least $d$ vertices by induction on $i$.
    We use $i = 0$ as the trivial base case.

    For $i > 0$, assume the induction hypothesis holds. That is, each of the previous parts $V_j$ for $j < i$ has a size of at least $d$, and therefore there are strictly fewer than $n/d$ of them.
    Take a vertex $u \in L_i$.
    By construction, each of the previous parts has at most $2\kappa$ edges to $u$.
    It follows:
    \begin{align*}
        \deg_{K_i}(u) = \deg_{G}(u) - \card{E[u, V \setminus V(K_i)]} > \deg_{G}(u) - \frac{n}{d}\cdot 2\kappa \geq \frac{d}{2}.
    \end{align*}
    To see why the last inequality holds, recall that $\kappa = 12\frac{\log n}{\log 1/(1-p)}$ and $d \geq \beta = \ceil{\sqrt{\frac{50 n\log n}{\log 1/(1-p)}}}$.
    Therefore, it holds $\kappa \leq \frac{d^2}{4n}$, i.e., $\frac{n}{d}\cdot 2\kappa \leq \frac{d}{2}$.
    The inequality then follows from $\deg_G(u) \geq d$.
    
    Let $0 \leq x \leq \deg_{K_i}(u)$ of the neighbors of $u$ be in $R_i$.
    At least one neighbor $v \in R_i$ has no neighbors outside $L_i$.
    Otherwise, there would be at least $x$ edges going out of $V_i$ from $R_i$, which together with the $\deg_{K_i}(u) - x$ edges going out of $V_i$ from $u$ results in more than $d/2 > 2\kappa$ edges going out of $V_i$. This contradicts with the choice of $V_i$.
    As a result, since $\deg_{K_i}(v) > \frac{d}{2}$, it follows $\card{L_i} \geq \frac{d}{2}$.
    Similarly, one can show that $\card{R_i} \geq \frac{d}{2}$ which implies $\card{V_i} \geq d$ and concludes the proof.
\end{proof}

\begin{claim} \label{clm:twice-the-size}
    In the part $G_i = G[L_i \cup R_i]$, for each left-Hall witness $(A, B)$, it holds
    \begin{align*}
        \card{\delta_{G_i}(A \cup B)} \leq 2 \card{E_i[A, \overline{B}]}.
    \end{align*}
\end{claim}
\begin{proof}
    Since every vertex in $L_i$ has a degree of at least $d$
    and every vertex in $R_i$ has a degree equal to $d$,
    it holds
    \begin{equation}
        \label{eq:mapping-global-bound}
        \card{E[A, \overline{B}]} - d \geq \card{E[\overline{A}, B]}.
    \end{equation}
    This follows from: $(i)$ $\delta_G(A) \geq d\card{A}$, $(ii)$ $\delta_G(B) = d\card{B}$, and $(iii)$ $\card{B} \leq \card{A} - 1$.
    
    By adding $\card{E[A, \overline{B}]}$ to both sides, we get
    \begin{align*}
        2\card{E[A, \overline{B}]} - d \geq \card{\delta_G(A \cup B)}.
    \end{align*}
    The claim can now be derived from the fact that there are at most $\frac{d}{2}$ edges going out of $L_i \cup R_i$ (\cref{clm:decomp}, \eqref{item:decomp-few-edges-between}).
    That is:
    \begin{align*}
        \card{\delta_{G_i}(A \cup B)}
        &\leq \card{\delta_G(A \cup B)} \\
        &\leq 2\card{E[A, \overline{B}]} - d \tag{by \eqref{eq:mapping-global-bound}} \\
        &= 2\card{E_i[A, \overline{B}]} + 2\card{E[A, V\setminus V(G_i)]} - d \\
        &\leq 2\card{E_i[A, \overline{B}]} \tag{by \cref{clm:decomp}, \eqref{item:decomp-few-edges-between}}
    \end{align*}
    This concludes the proof that the cut corresponding to the edges of a left-Hall witness has at most twice as many edges.
\end{proof}

\begin{proof}[Proof of \cref{clm:perfect-matching}]
    The proof proceeds by 
    \begin{enumerate}
        \item[$(i)$] partitioning the vertices into disjoint sets $\{L_i \cup R_i\}_i$ using \cref{clm:decomp},
        \item[$(ii)$] bounding the number of left-Hall witnesses of a certain size,
        \item[$(iii)$] applying a union bound to show that, with high probability, none of these witnesses survive, and therefore $G_i$ has a matching saturating $L_i$.
    \end{enumerate}

    Consider a part $G_i = G[L_i \cup R_i]$ from the decomposition of \cref{clm:decomp}.
    Each left-Hall witness $(A, B)$ has a corresponding cut $\delta_{G_i}(A \cup B)$ of at most twice the size (by \cref{clm:twice-the-size}), where recall the size of a left Hall witness is defined as $\card{E[A, \overline{B}]}$.
    Therefore, as the size of the min-cut in $G_i$ is at least $\kappa = 12\frac{\log n}{\log 1/(1-p)}$, each witness has a size of at least $\kappa / 2$, and the number of witnesses of size $c \kappa$ is bounded by $n^{4c}$ (by \cref{lem:number-of-minimal-cuts}).
    As a result, the probability that some witness of size $c\kappa$ survives is at most:
    \begin{align*}
        n^{4c}(1-p)^{c\kappa} \leq n^{-8c} \leq 1/n^4.
    \end{align*}
    Taking union over the $n^2$ possible values for $c$ implies that the probability of any left-Hall witness surviving in $G_i$ is at most $1/n^2$.
    That is, with probability $1 - 1/n^2$, the realized subgraph $G_i \cap G_p$ has a matching that saturates $L_i$.
    Taking union over the (at most $n/d$) parts implies there exists a matching that saturates $L$ with high probability.
\end{proof}

\begin{proof} [Proof of \cref{clm:almost-perfect-matching}]
    We create an auxiliary graph $G'$ by adding some edges.
    For every vertex $u \in R$, we add $d - \deg_G(u)$ edges to the vertices of $C$.
    It is possible to do so without creating any multi-edges since $\card{C} \geq d$.
    As a result, all the vertices of $R$ have a degree equal to $d$ in $G'$,
    and, by \cref{clm:perfect-matching},
    with high probability,
    there is a matching in $G'$ that saturates $G_p$.
    As $G$ and $G'$ only differ in edges adjacent to $C$, this implies that, with high probability, $G$ has a matching that saturates $C$.
\end{proof}

\section{\texorpdfstring{A Non-adaptive Algorithm for Bipartite Graphs: $\bm{O(n \log^2(n) / p)}$ Queries}
{A Non-adaptive Algorithm for Bipartite Graphs: O(n log^2(n) / p) Queries}}

\label{sec:na-nlogn}

\TheoremNAnlogn*

We begin by describing the algorithm.
First, for a sufficiently large $d = \Theta(\frac{\log n}{p})$ the algorithm iteratively computes a $d$-regular subgraph $H_i \subseteq G$, extracts a \emph{strong block} $C_i$ from $H_i$, and removes the vertices of $C_i$ from $G$.
More specifically, $C_i$ is an inclusion-minimal vertex set such that the number of outgoing edges $\card{\delta_{H_i}(C_i)}$ is at most $2\kappa$, where $\kappa = d/3$.
This stops when $G$ does not contain another $d$-regular subgraph.
At that point, the algorithm queries all the remaining edges and the edges of each block, $H_i[C_i]$.
The output consists of a perfect matching for each block $C_i$, and a maximal matching of the remaining edges.

\begin{algorithm}
\caption{Maximal matching for bipartite graph using $O(n \log^2(n) / p)$ non-adaptive queries} \label{alg:non-adaptive-nlogn}

    \textbf{Input:} 
    Bipartite graph $G = (V, E)$ with $V = L \cup R$

    $\kappa = \ceil{12 \frac{\log n}{\log 1/(1-p)}}, \quad d \gets 3\kappa$

    $Q \gets \emptyset, \quad i \gets 0$
    
    \While{there exists a $d$-regular subgraph $H_i \subseteq G$}{
        Let $C_i$ be a non-empty minimal vertex set with $\card{\delta_{H_i}(C_i)} \leq 2\kappa$

        $Q \gets Q \cup H_i[C_i]$

        $G \gets G \setminus C_i$
        
        $i \gets i+1$
    }

    $Q \gets Q \cup E(G)$

    Query $Q$ and let $Q_p$ be the set of realized edges

    For each $C_i$, compute a perfect matching $M_i \subseteq Q_p[C_i]$

    $M_R \gets $ maximal matching of $Q_p \setminus \bigcup_i C_i$

    \Return{ $M = \bigcup_i M_i \cup M_R$ }
\end{algorithm}

The remainder of this section is devoted to the correctness of \Cref{alg:non-adaptive-nlogn} and its query complexity.
To show correctness, we prove that indeed there exists a perfect matching for each block $C_i$ in the realized edges of $H_i[C_i]$, with high probability.
To show that the query complexity is $O(\frac{n \log^2(n)}{p})$, we invoke a theorem of \citet*{ChakrabortiJMM26}, which bounds the number of edges in a graph with no $d$-regular subgraphs.

We begin by studying the structure of the strong blocks.

\begin{claim}\label{clm:block-symmetry}
    Let $C$ be a strong block of a $d$-regular bipartite graph $H$, i.e., a minimal vertex set with $\card{\delta_{H}(C)} \leq 2\kappa$. Then, it holds that:
    \begin{enumerate}
        \item the minimum cut of $H[C]$ has at least $\kappa$ edges, and \label{item:block-min-cut}
        \item $\card{C_L} = \card{C_R}$, where $C_L$ and $C_R$ are the intersection of $C$ with the two parts of $H$.
        \label{item:block-symmetry}
    \end{enumerate}
\end{claim}
\begin{proof}
    The first property can be shown similarly to \cref{clm:decomp}.
    That is, the existence of a smaller cut would yield a subset of $C$ with fewer than $2\kappa$ outgoing edges, contradicting minimality.

    The second property relies on the regularity of $H$ and $d > 2\kappa$.
    Consider the number of edges adjacent to $C_L$ versus those adjacent to $C_R$:
    $$\card{\delta_H(C_L)} = d\card{C_L} = \card{E_H[C_L, C_R]} + \card{E_H[C_L, R \setminus C_R]},$$
    and
    $$
    \card{\delta_H(C_R)} = d\card{C_R} = \card{E_H[C_L, C_R]} + \card{E_H[L \setminus C_L, C_R]}.
    $$
    Subtracting the two gives:
    $$
    d(\card{C_L} - \card{C_R}) = \card{E_H[C_L, R \setminus C_R]} - \card{E_H[L \setminus C_L, C_R]} \leq \card{E_H[C_L, R \setminus C_R]} + \card{E_H[L \setminus C_L, C_R]} \leq 2\kappa,
    $$
    where the last inequality follows from the choice of $C$.
    Similarly, from considering $\card{\delta_H(C_R)} - \card{\delta_H(C_L)}$, it follows that $d(\card{C_L} - \card{C_R}) \geq -2\kappa$.
    Observe that $d(\card{C_L}-\card{C_R})$ is an integral multiple of $d$, while it is also between $-2\kappa$ and $2\kappa$.
    Therefore, since $2\kappa < d$, we have $\card{C_L} - \card{C_R} = 0$.
\end{proof}

\begin{lemma}\label{clm:block-perfect-matching}
    Let $C$ be a strong block of a $d$-regular bipartite graph $H$.
    Then, the realized edges of $H[C]$ contain a perfect matching of $C$, with high probability.
\end{lemma}
\begin{proof}
    We take a similar approach to the proof of \cref{clm:perfect-matching} to show that, with high probability, no Hall witness of $C$ survives. Take a Hall witness $A, B$, where $A \subseteq C_L$, $B \subseteq C_R$, and $\card{A} > \card{B}$. 
    Recall that the size of a Hall witness is defined as the number of associated edges $\card{E_H[A, C_R \setminus B]}$, and the witness is mapped to the cut $\delta_{H[C]}(A \cup B)$. The proof proceeds by:
    \begin{itemize}
        \item[$(i)$] showing $\card{\delta_{H[C]}(A \cup B)} \leq 2\card{E_H[A, C_R \setminus B]}$, and \label{item:block-perfect-matching-1}
        \item[$(ii)$] using the above to bound the number of witnesses of size $c\kappa$, and taking a union bound over all witnesses to show that none survive with high probability.
    \end{itemize}

    For the first item, we can essentially argue that, considering $H$, there are at least $d$ more edges going out of $A$ than there are going out of $B$.
    Restricting to $H[C]$ distorts this inequality by at most $2\kappa$, which is strictly less than $d$. Formally, we have
    $$
    \card{\delta_{H[C]}(B)} \leq \card{\delta_H(B)} \leq \card{\delta_H(A)}-d \leq \card{\delta_{H[C]}(A)} -d + 2\kappa \leq \card{\delta_{H[C]}(A)},
    $$
    where the first inequality follows from $H[C] \subseteq H$, the second follows from $\card{A} > \card{B}$ and the $d$-regularity of $H$, the third follows from the choice of $C$, and the last inequality follows from $d = 3\kappa$.
    Subtracting $\card{E_H[A, B]}$ from both sides gives
    $$
    \card{E_{H}(C_L \setminus A, B)} \leq \card{E_{H}(A, C_R\setminus B)},
    $$
    and it follows
    \begin{align*}
        \card{\delta_{H[C]}(A \cup B)} 
        &= \card{E_{H}(A, C_R\setminus B)} + \card{E_{H}(C_L \setminus A, B)} \\
        &\leq 2 \card{E_{H}(A, C_R\setminus B)}.
    \end{align*}

    To complete the proof, recall that $C$ has a perfect matching if and only if no Hall witnesses survive in the realized subgraph.
    Furthermore, by \hyperref[item:block-perfect-matching-1]{$(i)$} above, a witness of size $c\kappa$ is mapped to a cut of size at most $2c\kappa$.
    Additionally, by \cref{lem:number-of-minimal-cuts}, since $H[C]$ has a min cut of at least $\kappa$, there are at most $n^{4c}$ such witnesses of size $c\kappa$.
    Therefore, the probability that any witness of size $c\kappa$ survives is at most:
    $$
    n^{4c}(1-p)^{c\kappa} \leq n^{-8c} \leq \frac{1}{n^4},
    $$
    where the first inequality follows from the choice of $\kappa$, and the second follows from $c \geq \frac{1}{2}$.
    Taking a union over the $n^2$ possible values for $c$, it follows that with probability at least $1 - \frac{1}{n^2}$ no Hall witness survives, and $C$ has a perfect matching in the realized edges of $H[C]$.
\end{proof}

To complete the proof we need a theorem of \citet*{ChakrabortiJMM26} which bounds the number of edges in a graph that does not include a $d$-regular subgraph.

\begin{lemma}[\cite{ChakrabortiJMM26}] \label{lem:cjmm}
    If a graph $G$ contains no $d$-regular subgraph, where $d \leq n/2$, then it holds that $$\card{E(G)} = O(nd \log(n /d)).$$
\end{lemma}

\begin{proof}[Proof of \cref{thm:na-nlogn}]
    Correctness follows from \cref{clm:block-perfect-matching}:
    with high probability, every extracted strong block $C_i$ is perfectly matched through the realized edges in $H_i[C_i]$.
    We can argue the maximality of $M = \bigcup_i M_i \cup M_R$ with respect to $G_p$ as follows.
    Take any edge $e \in G_p$.
    If $e$ has an endpoint in one of the blocks, then that endpoint is matched by one of the perfect matchings $M_i \in C_i$.
    If $e$ has no endpoint in the blocks, then it is queried by the algorithm, i.e., $e \in Q_p$.
    Therefore, at least one endpoint of $e$ must be matched in $M_R$.

    To analyze the number of queries, we divide them into two groups: (1) the edges inside the blocks, and (2) the edges not adjacent to any of the blocks.
    Since each subgraph $H_i$ is $d$-regular, the number of queried edges inside the block $C_i$, that is $\card{E(H_i[C_i])}$, is at most $d\card{C_i} / 2$.
    Therefore, the total number of edges queried inside the blocks is at most $O(nd) = O(n \log(n) / p)$.
    To bound the number of edges in the second group, note that the algorithm stops extracting strong blocks only when there are no $d$-regular subgraphs remaining.
    By \cref{lem:cjmm}, either $2d$ is larger than the number of remaining vertices, in which case the number of edges is smaller than $d^2 = O(\frac{n \log n}{p})$; or $2d$ is smaller than the number of remaining vertices, in which case the number of remaining edges is at most $O(nd \log (n/d) ) = O(n \log^2(n) / p).$
\end{proof}

\section{\texorpdfstring{An Efficient Non-adaptive Algorithm for Regular Bipartite Graphs: $\bm{O(n \log(n)/p)}$ Queries}
{An Efficient Non-adaptive Algorithm for Regular Bipartite Graphs: O(n log(n)/p) Queries}}
\label{sec:na-regular-nlogn}

\TheoremNARegularnlogn*

Given a $d$-regular bipartite graph $G$, the algorithm operates as follows (formalized as \Cref{alg:non-adaptive-regular-nlogn}).
First, if $d = O(\frac{\log n}{p})$, then all the edges are queried and a maximal matching is trivially reported in the realized subset.
Therefore, we can assume for the rest of this section that $d = \Omega(\frac{\log n}{p})$.
Similar to \cref{sec:na,sec:na-nlogn} the graph is decomposed into blocks:
Iteratively, the algorithm extracts a minimal vertex set $V_i$ with at most $2\kappa$ outgoing edges in the remaining graph, and removes them, where $\kappa = d/16$.

Once every vertex is assigned to a block, we define a \emph{deficiency} $b_v = d - \deg_{G[V_i]}(v)$ for each vertex $v \in V_i$, which is the number of neighbors it has outside its own block.
The algorithm constructs a set of \emph{ports} $P$ which includes each vertex with probability $\pi(v) = \min(1, \rho b(v))$, where $\rho = \Theta(\frac{\log n}{d})$
The query set $Q$ includes every edge adjacent to $P$ deterministically, and each edge not adjacent to $P$ with probability $q$.

We show that, for each block $V_i$, with high probability, the algorithm can match all non-port vertices $V_i \setminus P$, using the the subset of internal edges that is queried and realized, $Q_p[V_i]$.
Finally, after removing the vertices matched in the previous state, the algorithm computes a maximal matching with respect to $Q_p$ and adds it to the output.
Maximality with respect to $G_p$ is ensured by the fact that all the edges adjacent to $P$ have been queried.

\begin{algorithm}
\caption{Maximal matching for regular bipartite graph using $O(n \log(n) / p)$ non-adaptive queries and polynomial time} \label{alg:non-adaptive-regular-nlogn}
    \SetKwFor{With}{With}{do}{}

    \textbf{Input:} 
    Bipartite $d$-regular graph graph $G = (V, E)$

    \If{$d < \frac{256 \log n}{p}$}{Query the entire graph and return a maximal matching of the realized edges}

    $\kappa \gets \frac{d}{16}, \quad q \gets \frac{256 \log n}{pd}, \quad \rho = pq$

    $H = G, \quad k \gets 0$
    
    \While{$H$ is non-empty}{
        $k \gets k + 1$
        
        Let $V_k \subseteq V(H)$ be a non-empty minimal vertex set with $\delta_H(V_k) \leq 2\kappa$.

        $H = H \setminus V_k$
    }

    $P \gets \emptyset $
    
    \For{each vertex $v \in V(G)$}{
        Let $V_i$ be the block containing $v$

        $b(v) \gets d - \deg_{G[V_i]}(v)$

        $\pi_v \gets \min(1, \rho b(v))$

        \With{probability $\pi(v)$}{
            $P \gets P \cup v$
        }
    }

    Let $Q$ include all the edges adjacent to $P$ and each remaining edge with probability $q$

    Query the edges in $Q$ and let $Q_p$ be the realized subgraph

    \For{each block $V_i$}{
        $M_i \gets $ a matching saturating $V_i \setminus P$ using the edges of $Q_p[V_i]$ \label{step:no-port-matching}
    }

    $M_R \gets $ a maximal matching of $Q_p \setminus \bigcup_i V(M_i)$

    \Return{$M = \bigcup_i M_i \cup M_R$ }
\end{algorithm}

We begin by proving some properties of the extracted blocks. The second property is essential for bounding the number of port vertices, $\card{P}$.
\begin{claim} \label{clm:regular-blocks}
    Let $V_1, V_2, \ldots, V_k$ be the blocks computed by \Cref{alg:non-adaptive-regular-nlogn}.
    Then, it holds that:
    \begin{enumerate}
        \item the minimum cut of $G[V_i]$ has at least $\kappa$ edges,
        \item $k \leq \frac{3n}{d}$ and, therefore, the number of edges between blocks is at most $k \cdot 2\kappa \leq \frac{6n\kappa}{d} \leq \frac{3}{8}n$.
    \end{enumerate}
\end{claim}

\begin{proof}
    The first property can be shown similarly to \cref{clm:decomp,clm:block-symmetry}.
    That is, the existence of a smaller cut would yield a subset of $C$ with fewer than $2\kappa$ outgoing edges, contradicting minimality.

    To prove the second property, we first define a small block, as a block with $\card{V_i} < \frac{d}{2}$.
    Note that the number of large blocks can be trivially bounded by $\frac{2n}{d}$. Therefore, to bound $k$, it suffices to bound the number of small blocks. Intuitively, we argue that since the graph is $d$-regular, the small blocks must have many outgoing edges, which allows us to bound the number of small blocks.

    We bound the number of small blocks by bounding the total number of vertices in small blocks. Let 
    $$S = \sum_{i: V_i \text{ small}}\card{V_i}.$$
    For each block $V_i$, let $e_i^-$ be the number of edges between earlier blocks and $V_i$, and let $e_i^+$ be the number of edges between $V_i$ and later edges. 

    For every small block $V_i$, it holds that
    $$
    2\card{E(G[V_i])} \leq \card{V_i}^2 \leq \frac{d\card{V_i}}{2}.
    $$
    From the $d$-regularity of the graph, it follows that
    $$
    d\card{V_i} = 2\card{E(G[V_i])} + e^-_i + e^+_i \leq 
    \frac{d\card{V_i}}{2} + e^-_i + e^+_i,
    $$
    which implies that 
    $$
    e^-_i + e^+_i \geq \frac{d \card{V_i}}{2}.
    $$
    By construction, it holds that $e^+_i \leq 2\kappa = \frac{d}{8}$. Therefore, we have
    $$
    e^-_i \geq \frac{d \card{V_i}}{2} - \frac{d}{8} \geq \frac{3d}{8}\card{V_i}.
    $$
    Finally, we note that the sum of $e_i^-$ for small blocks is at most equal to the number of edges between the blocks, which is at most $k\cdot 2\kappa \leq \frac{d}{8}k$ since there are at most $2\kappa$ edges going from a block to later blocks.
    That is,
    $$
    \frac{d}{8}k \geq \sum_{i: V_i \text{ small}} e_i^- \geq \sum_{i: V_i \text{ small}} \frac{3d}{8}\card{V_i} = \frac{3d}{8} S.
    $$
    Therefore, it follows that $S \leq \frac{k}{3}$.
    Recalling that there are at most $\frac{2n}{d}$ large blocks,
    it holds that $k \leq \frac{k}{3} + \frac{2n}{d}$ and hence $k \leq \frac{3n}{d}$.
\end{proof}

\begin{claim} \label{clm:no-port-matching}
    With high probability, $Q_p[V_i]$ contains a matching saturating $V_i \setminus P$.
\end{claim}
\begin{proof}
    Let $L_i = L \cap V_i$ and $R_i = R \cap V_i$ be the intersection of the $i$-th block with the two parts of $G$,
    and let $G_i = G[V_i]$ be the subgraph induced by $V_i$.
    We show that, with high probability, there exists a matching saturating $L_i \setminus P$. Symmetrically, the argument holds for $R_i \setminus P$. Then, by \cref{clm:saturate-both}, there exists a matching that saturates both $L_i \setminus P$ and $R_i \setminus P$.

    To show that there exists a matching that saturates $L_i \setminus P$, for each witness $(A, B)$, where $A \subseteq L_i$, $B \subseteq R_i$, and $\card{A} > \card{B}$, we need to bound the probability that the witness survives (i.e., no edge of $Q \cap E[A, R_i \setminus B]$ is realized) \emph{and} $A$ contains no ports.
    If $\pi(v) = 1$ for any $v \in A$, then $A$ will have a port with probability $1$.
    Therefore, we can assume that $\pi(v) = \rho b(v)$ for all $v \in A$.
    We remark that as opposed to \cref{sec:na,sec:na-nlogn}, it does not generally hold that $\card{\delta_{G_i}(A \cup B)} \leq 2\card{E[A, R_i \setminus B]}$.
    Instead, we need to show that 
    \begin{equation}
        \card{\delta_{G_i}(A \cup B)} \leq 2\card{E[A, R_i \setminus B]} + b(A), \label{eq:no-port-matching}
    \end{equation}
    where $b(A) := \sum_{v\in A} b(v)$.
    Intuitively, \eqref{eq:no-port-matching} states that $\card{\delta_{G_i}(A \cup B)} \leq 2\card{E[A, R_i \setminus B]}$ is violated only when many edges are leaving the block and, as a result, distorting the degrees inside the block.

    To prove \eqref{eq:no-port-matching}, consider the number of edges adjacent to $A$ and those adjacent to $B$. By $d$-regularity, it holds:
    $$
    d\card{A} = \card{E[A, B]} + \card{E[A, R_i \setminus B]} + b(A)
    \qquad \text{and} \qquad
    d\card{B} = \card{E[A, B]} + \card{E[L_i \setminus A, B]} + b(B).
    $$
    Subtracting the two yields:
    $$
    d(\card{A} - \card{B}) = \card{E[A, R_i \setminus B]} - \card{E[L_i \setminus A, B]} + b(A) - b(B).
    $$
    By $\card{A} > \card{B}$ and $b(B) \geq 0$, this implies that 
    $$
    \card{E[L_i \setminus A, B]} \leq \card{E[A, R_i \setminus B]} + b(A),
    $$
    and adding $\card{E[A, R_i \setminus B]}$ to both sides yields \eqref{eq:no-port-matching}.

    Now, we bound the probability that no edges in $Q \cap E[A, R_i \setminus B]$ are realized and $A$ contains no ports. Recall that an edge appears in $Q$ with probability at least $q$ and is realized independently with probability $p$, and $pq = \rho$.
    \begin{align*}
    (1 - \rho)^{\card{E[A, R_i \setminus B]}} \cdot \prod_{v \in A} (1 - \pi(v)) &\leq e^{-\rho{\card{E[A, R_i \setminus B]} - \sum_{v\in A} \pi(v)}  }  \\
    &\leq e^{-\rho\card{E[A, R_i \setminus B]} - \rho b(A)}\\
    &\leq e^{-\rho \card{\delta_{G_i}(A\cup B)} /2},
    \end{align*}
    where the first inequality follows from $\pi(v) = \rho b(v)$, and the second follows from \eqref{eq:no-port-matching}.

    Now we apply a union bound over all such witnesses.
    Since $G_i$ has a minimum cut of at least $\kappa$ (\cref{clm:regular-blocks}), by \cref{lem:number-of-minimal-cuts}, the number of cuts of size $c\kappa$ is $O(n^{2c})$.
    There are at most two witnesses mapped to the same cut.
    Therefore, among the witnesses mapped to a cut of size $c\kappa$, the probability that any of them survives and has no ports on the left side is at most:
    $$
    n^{2c}e^{-\rho c\kappa/2} = n^{2c}e^{-8c\log n} = n^{-6c} \leq n^{-6}.
    $$
    Taking a union over all $n^2$ possible values of $c$, there is a matching in $Q_p[V_i]$ that saturates $L_i \setminus P$ with probability $1 - n^{-4}$.
\end{proof}

\begin{proof}[Proof of \cref{thm:na-regular-nlogn}]
    First, we show correctness, i.e., that the output matching $M  = \bigcup_i M_i \cup M_R$ is maximal with respect to $G_p$.
    By \cref{clm:no-port-matching}, with high probability, there exists a matching $M_i \subseteq Q_p[V_i]$ that saturates all the non-port vertices of $V_i$, which the algorithm finds in step \ref{step:no-port-matching}.
    To see the maximality $M$, take any realized edge $e \in G_p$.
    If one of the endpoints of $e$ is a non-port vertex, then it must be matched in the corresponding $M_i$.
    Otherwise, since both endpoints of $e$ are ports, the algorithm must have included $e$ in $Q$, and therefore $e \in Q_p$.
    Hence, at least one of the endpoints must be matched in $M_R$.
    This completes the proof of maximality.

    To bound the query complexity, we divide the queried edges into two groups: (1) edges adjacent to $P$ which are queried deterministically, and (2) the remaining edges that are queried with probability $q$.
    The expected number of edges in the second group is $$nd \cdot q = \frac{256 n \log n}{p}.$$
    By the Chernoff bound, the number of edges does not exceed twice this value with high probability. 
    For the first group, we bound the number of edges by $d\card{P}$.
    The probability that a vertex appears in $P$ is $\pi(v) \leq \rho b(v)$.
    Therefore, the expected number of vertices in $P$ is at most $\rho \sum_v b(v)$.
    This sum is equal to the number of edges between the blocks multiplied by two, which is at most $3n/4$ by \cref{clm:regular-blocks}.
    Hence, we have:
    $$
    \E[d\card{P}] \leq d \rho \sum_v b(v) \leq \frac{3d\rho n}{4} = O(n \log n).
    $$
    By the Chernoff bound, the number of edges does not exceed twice this value with high probability.

    Finally, we argue that \Cref{alg:non-adaptive-regular-nlogn} can be implemented in polynomial times.
    For the block decomposition, a minimal vertex set can be found as follows:
    In each step, letting $H$ be the unassigned vertices, the algorithm starts with $C = V(H)$, and then shrinks $C$ until it becomes minimal.
    Assume that $C$ is not minimal, meaning there exists a $\emptyset \neq C' \subsetneq C$ with $\delta_H(C') \leq 2\kappa$.
    To shrink $C$, the algorithm computes the smallest cut $(C', V \setminus C')$ with $\emptyset \neq C' \subsetneq C$.
    Such a cut can be computed by iterating over every pair of vertices $u, v \in C$, contracting $v \cup (V(H) \setminus C)$, and then computing the minimum $u$-$v$ cut.
    If the computed cut has at most $2\kappa$, then $C$ is replaced with the source side $C'$.
    Otherwise, $C$ is minimal and the algorithm stops.

    It remains to show how the matchings $M_i$ are obtained.
    To compute a matching $M_i \subseteq Q_p[V_i]$ that saturates $V_i \setminus P$ (assuming it exists), the algorithm can use maximum-weight matching.
    Each edge is given a weight $\{0, 1, 2\}$ equal to the number of its non-port endpoints.
    The maximum-weight matching has a weight of $\card{L_i \setminus P} + \card{R_i \setminus P}$ and saturates all the non-port vertices of $V_i$.
    This concludes the proof.
\end{proof}
\section{A Simple Algorithm: \texorpdfstring{$\bm{O(\log (n) / p)}$}{O(\log(n)/p)} Rounds of Adaptivity and \texorpdfstring{$\bm{O(n/p)}$}{O(n/p)} Queries} \label{section:log-n-adpative}

In this section, we prove the following theorem for adaptive stochastic maximal matching in general graphs.

\TheoremALog*

The algorithm proceeds by iteratively querying a matching from $G$.
Each round, a subgraph $\mc{G}$ is created by sampling each edge with probability $p$, a maximum matching $\MM(\mc{G})$ is queried,
and the realized edges are added to the output.
Then, the matched vertices and all the queried edges are removed from the graph (see \cref{alg:log-n-adaptive}).
This results in $\ol{M}(G) := \E[\mu(G_p)]$ decreasing by a factor of $(1-p)$ each time.
Hence, with high probability, $\ol{M}(G)$ reaches zero after $O(\log_{1/(1-p)}n) = O(\log(n)/p)$ rounds, at which point a maximal matching has been found.
Furthermore, the expected query size in each round can be bounded by $\ol{M}(G)/p$, which forms a geometric series where the largest term is at most $n/2$ and the ratio is $(1 - p)$, resulting in a total of $O(n/p)$ queries in expectation.

In this section, for any subgraph $H$, we use $H'$ to denote the realized part $H \cap G_p$.
Also, we note that $\mc{G}_i$ in \cref{alg:log-n-adaptive} is generated by the algorithm and is in no way connected to the actual realization $G_p$.

\begin{algorithm}[H]\caption{Maximal matching with $O(\log n)$ rounds of adaptivity.}\label{alg:log-n-adaptive}
        \textbf{Input:} Graph \( G = (V, E) \) and realization probability $p \in [0, 1]$

        Let $R = 10 \log_{1/(1-p)} n$

        $G_1 \gets G$
        
        \For{$i = 1$ to $R$}{
            Draw a sample subgraph $\mc{G}_i \subseteq G_i$, and compute a maximum matching $M_i = \MM(\mc{G}_i)$

            Query $M_i$ and let $M'_i$ be the set of realized edges

            $G_{i+1} \gets (G_i \setminus M_i)\setminus V(M'_i)$
        }

        \Return{$\bigcup_i M'_i$}
\end{algorithm}

First, we can easily obtain:
\begin{observation}
    It holds that $\E[\card{M'_i}] = p\E[\card{M_i}] = p \ol{M}(G_i)$.
\end{observation}

Then, we show that $\ol{M}(G_i)$ is decreased by $\E[M'_i]$ in expectation.
\begin{claim} \label{clm:olM-drop-rate}
    For each round $i$, fixing $G_i$ and taking expectation over $M'_i$, it holds $\E[ \card{M'_i} + \ol{M}(G_{i+1}) ] \leq \ol{M}(G_i)$.
\end{claim}

\begin{proof}
    Recall that $\ol{M}(G_i)$ is defined as the expected size of the maximum matching in the realized subgraph $G'_i \subseteq G_i$.
    To prove the inequality, we present a method for constructing a matching of expected size $\E[ \card{M'_i} + \ol{M}(G_{i+1}) ]$ in $G'_i$.
    First, the realization of the edges in $M_i$ is revealed and the edges $M'_i$ (realized part of $M_i$) are added to the matching.
    Then, the realization of the rest of the graph is revealed, and a second maximum matching $M''$ is chosen therein.
    The expected size of $M''$ is $\ol{M}(G_{i+1})$ by definition.
    Therefore, $M'_i$ and $M''$ together form a matching of the desired expected size in the realized subgraph of $G_i$.
\end{proof}

Applying \cref{clm:olM-drop-rate} inductively, we obtain:
\begin{corollary} \label{cor:log-n-adaptive-small-size}
    $\E[\ol{M}(G_{i+1})] \leq (1-p) \E[\ol{M}(G_i)] \leq (1 - p)^i \ol{M}(G)$.
\end{corollary}

\begin{claim}
    \cref{alg:log-n-adaptive} returns a maximal matching with high probability.
\end{claim}

\begin{proof}
    Utilizing \cref{cor:log-n-adaptive-small-size} and the Markov inequality, we can derive $G_{R + 1}$ is empty with high probability. It holds:
    \begin{align*}
        \E[\ol{M}(G_{R + 1})] \leq (1 - p)^R \ol{M}(G) \leq (1 - p)^R n \leq \frac{1}{n^9}.
    \end{align*}
    Therefore,
    \begin{equation*}
    \Pr[E(G_{R + 1}) \neq \emptyset] \leq \Pr[\ol{M}(G_{R + 1}) \geq p] \leq \frac{1}{p} \E[\ol{M}(G_{R + 1})] \leq \frac{1}{n^9p}. 
    \end{equation*}
    Here, the first inequality holds since whenever $G_{R+1}$ is non-empty (has at least one edge), $\ol{M}(G_{R+1})$ is at least $p$. 
    The probability $\frac{1}{n^9p}$ constitutes high probability, since $p = \Omega(\frac{\log n}{n})$.
\end{proof}

\begin{claim}
    The total number of queries is at most $\ol{M}(G) / p \leq n / p$ in expectation.
\end{claim}
\begin{proof}
    The expected number of queries in the $i$-th round is $\E[\ol{M}(G_i)] \leq (1 - p)^{i-1}\ol{M}(G)$. The claim follows by summing the value over all $i \geq 1$.
\end{proof}

Finally, we note that while \cref{alg:log-n-adaptive} does not use any of the sophisticated algorithms for stochastic maximum matching approximation, it matches (up to constants) the best round and query complexity of repeatedly using a stochastic maximum matching approximation as a subroutine.
That is, considering an algorithm that repeatedly $(1 - \epsilon)$-approximates the maximum matching of the realized subgraph and removes the matched vertices, even a query complexity of $O(\frac{n}{p})$ for the maximum matching subroutine, would yield a round complexity of $O(\frac{\log n}{\epsilon})$ and a query complexity of $O(\frac{n}{\epsilon p})$.

\section{\texorpdfstring{A Trade-off: $\bm{1/\epsilon}$ Rounds of Adaptivity and $\bm{\Ot(n^{1+\epsilon}/p)}$ Queries}
{A Trade-off: 1/epsilon Rounds of Adaptivity and O~(n^(1+epsilon)/p) Queries}} \label{sec:tradeoff}

In this section, we establish a trade-off between the degree of adaptivity (number of adaptive rounds) and the total number of queries:
\TheoremTradeOff*

Reparameterized with $\alpha = n^\epsilon$, this is equivalent to computing a maximal matching in $\ceil{\log_\alpha n}$ rounds using $\Ot(\alpha n / p)$ queries, where $1 < \alpha \leq n$. 

On a high level, the algorithm operates by iteratively decreasing the degrees by a factor of $\alpha$.
In each round, about $\frac{\alpha \log n}{p}$ edges are sampled adjacent to every vertex (i.e., sampled with probability $\Theta\left(\frac{\alpha \log n}{p \deg(v)}\right)$ for a vertex $v$).
Then, the sampled edges are queried, and a maximal matching is computed among them greedily:
Processing the vertices one by one, for a vertex $v$, if one of its sampled edges is realized and the other endpoint has not been matched, then the edge is added to the matching. 
All the matched vertices along with all the queried edges (realized or not) are removed from the graph.

As a result, the degree of every vertex drops by a factor of $\alpha$ with high probability. To see this, consider the moment when a vertex $v$ is being processed.
If more than $\deg(v) / \alpha$ neighbors of $v$ are still unmatched, then at least one of them will be sampled and realized with high probability (recall the sampling probability is $\Theta\left(\frac{\alpha \log n}{p \deg(v)}\right)$ and the realization probability is $p$) in which case $v$ is matched.
Therefore, each vertex is either matched or its degree decreases by a factor of $\alpha$.

\begin{algorithm}
\caption{Maximal matching with $1/\epsilon$ rounds and $\Ot(n^{1 + \epsilon}/p)$ total queries}
\label{alg:adaptive-trade-off}
\textbf{Input:} Graph $G = (V, E)$, realization probability $p \in [0, 1]$, and a parameter $\alpha = n^\epsilon$

$G_1 \gets G, \quad M \gets \emptyset$

\For{$i = 1$ to $\ceil{\log_{\alpha} n}$}{
    \For{$v \in V(G_i)$}{
        $q_v \gets \min\left(1, \frac{10\alpha \log n}{p \deg_{G_i}(v)}\right)$ 
        
        $S_v \gets $ sample of edges from $E(G_i)$ adjacent to $v$, with sampling  probability $q_v$
    }
    
    Query $\bigcup_{v \in V(G_i)} S_v$

    \For{$v \in V(G_i)$ \label{step:algto-greedy-loop}}{
        \If {there is a realized edge $(v, u) \in S_v$ such that $u$ is unmatched}{
            $M \gets M \cup {(v,u)}$
        }        
    }

    $G_{i+1} \gets G \setminus V(M) \setminus \bigcup_v S_v$
}

\Return{$M$}
    
\end{algorithm}

\begin{claim} \label{clm:algto-degrees}
    After each round, with high probability, the degree of each surviving vertex either becomes zero or drops by a factor of $\alpha$.
\end{claim}
\begin{proof}
    Consider a vertex $v$ surviving round $i-1$.
    At the start of the round $i$,
    if $\deg_{G_i}(v) \leq \frac{10 \alpha \log n}{p}$, then $q_v$ equals $1$.
    Therefore, all the edges of $v$ are queried and removed in round $i$.

    Otherwise, if $\deg_{G_i}(v) > \frac{10 \alpha \log n}{p}$, each edge of $v$ is sampled with probability $q_v = \frac{10\alpha \log n}{p \deg_{G_i}(v)}$.
    Furthermore each sampled edge is realized with a probability $p$.
    Consider the number of unmatched neighbors of $v$, when it is being processed in step \ref{step:algto-greedy-loop}.
    If the number of such neighbors is at least $\deg_{G_i(v)} / \alpha$, then the probability of $v$ not being matched in round $i$ is at most:
    \begin{align*}
        \left(1 - \frac{10\alpha \log n}{p \deg_{G_i}(v)} \cdot p\right)^{\deg_{G_i}(v)/\alpha} \leq e^{-10 \log n} \leq \frac{1}{n^{10}}.
    \end{align*}
    Here, $\frac{10\alpha \log n}{p \deg_{G_i}(v)} \cdot p$ denotes the probability that a specific edge is sampled and realized, and the first inequality follows from $1 + x \leq e^x$.
    In other words, with high probability, either $v$ becomes matched or it has a remaining degree of at most $\deg_{G_i(v)} / \alpha$. This establishes the claim.
\end{proof}

\begin{claim}
    \cref{alg:adaptive-trade-off} computes a maximal matching with high probability.
\end{claim}
\begin{proof}
    To prove the claim, we show that the remaining graph at the end of the for loop contains no edges with high probability.
    This implies that the matching $M$ is maximal since an edge is removed in one of two cases: $(i)$ one of its endpoints is matched in $M$, or
    $(ii)$ it was queried and not realized.
    
    The remaining graph is empty since every vertex $v$ starts with a degree of at most $n$,
    and in every round that $v$ survives (i.e., it is not matched), its degree drops by at least a factor of $\alpha$, by \cref{clm:algto-degrees}.
    Therefore, at the start of the last round, if $v$ has not already been matched, its degree is at most $\alpha$, and hence $q_v$ equals $1$.
    This implies that either $v$ gets matched in one of the $\ceil{\log_\alpha n}$ rounds, or all its edges are removed by the end of the last round, which concludes the proof.
\end{proof}

\begin{claim}
    \cref{alg:adaptive-trade-off} makes $\Ot(\alpha n/p)$ queries with high probability.
\end{claim}
\begin{proof}
    We show that, with high probability, in each round, for each vertex $v$, it holds $\card{S_v} = \Ot(\alpha /p)$.
    As there are $n$ vertices and at most $\log n$ rounds, this implies that with high probability the total number of queries is $\Ot(\alpha n / p)$.

    For a vertex $v$ in round $i$, we consider two cases: (1) It holds $\deg_{G_i}(v) \leq (10 \alpha \log n)/p$. In this case, we have $q_v = 1$, and all the adjacent edges are added to $S_v$. Therefore the size of $S_v$ is at most $(10 \alpha \log n)/p = \Ot(\alpha / p)$.
    (2) It holds $\deg_{G_i}(v) > (10 \alpha \log n)/p$.
    In this case, $q_v$ equals $\frac{10 \alpha \log n}{p \deg_{G_i}(v)}$.
    As a result, the number of samples $\card{S_v}$ has a binomial distribution with mean $(10 \alpha \log n)/p \geq 10\log n$.
    Hence, by the Chernoff bound, $\card{S_v}$ does not exceed $\Ot(\alpha / p)$ with high probability. The claim follows.
\end{proof}

\subsection*{Acknowledgments}
We thank anonymous reviewers for their helpful comments.

\subsection*{AI Disclosure}
We interacted with GPT-5.6 Sol to obtain the result in~\cref{sec:na-nlogn,sec:na-regular-nlogn}, building on our high-level ideas and the algorithm developed in~\cref{sec:na}. GPT-5.6 Sol and Opus 5 were also used to improve the clarity and quality of the writing. The authors independently verified the correctness and originality of all content, including all cited references.  

\bibliographystyle{plainnat}
\bibliography{refs}

\end{document}